\PassOptionsToPackage{table}{xcolor}
\documentclass[11pt, a4paper, nonumbering]{deepmind}

\usepackage{url}
\usepackage[authoryear,round]{natbib}
\usepackage{xcolor}
\usepackage{xspace}
\usepackage{listings}
\usepackage{cleveref}
\usepackage{multirow}
\usepackage{hyperref}
\usepackage{adjustbox}
\usepackage{caption}
\usepackage{float}
\usepackage[tight]{units}
\usepackage{longtable}
\usepackage{array}
\usepackage{tabularx}
\usepackage{annotate-equations}
\usepackage{placeins}
\usepackage{amsmath}
\usepackage{amssymb}
\usepackage{booktabs}
\usepackage{colortbl}
\definecolor{tabhead}{HTML}{DDDACB}
\definecolor{tabband}{HTML}{F0EEE6}
\definecolor{tabpale}{HTML}{FAF9F5}
\newcommand{\hd}[1]{{\bfseries\boldmath #1}}
\usepackage{multibib}
\newcites{si}{References}

\makeatletter
\renewcommand\AB@affilsepx{\protect\\\protect\Affilfont}
\makeatother
\newcommand{\qband}[1]{\rowcolor{tabband}\multicolumn{6}{l}{\textbf{#1}} \\}

\makeatletter
\newcommand{\secanchor}[2]{\phantomsection\edef\@currentlabel{#1}\label{#2}}
\makeatother

\newcommand{\rothead}[1]{\rotatebox[origin=lB]{90}{\strut#1}}


\graphicspath{{figures/}}

\floatstyle{ruled}
\newfloat{algorithm}{tbp}{loa}
\floatname{algorithm}{Algorithm}

\newcommand{\ms}{m$^3$\,s$^{-1}$\xspace}
\xspaceaddexceptions{]}
\newcommand{\Cr}{\mathrm{Cr}}

\title{SURGE: GPU-parallel river routing with the implicit kinematic wave}
\author[1]{Zhanwei Liu}
\author[1,2]{Jiangchao Qiu}
\author[3]{Peter Burek}
\author[4]{Ming Pan}
\author[5]{Kei Yoshimura}
\author[6,7]{Hyungjun Kim}
\makeatletter\ifdefined\AB@authnote\let\AB@authnoteorig\AB@authnote\def\AB@authnote#1{\AB@authnoteorig{#1*}}\fi\makeatother
\author[1]{Xiaogang He}
\makeatletter\ifdefined\AB@authnoteorig\let\AB@authnote\AB@authnoteorig\fi\makeatother

\affil[1]{Department of Civil and Environmental Engineering, National University of Singapore, Singapore}
\affil[2]{Key Laboratory of River Basin Digital Twinning of Ministry of Water Resources, Faculty of Innovation Engineering, Macau University of Science and Technology, Macao, China}
\affil[3]{Water Security Research Group, Biodiversity and Natural Resources Program, International Institute for Applied Systems Analysis (IIASA), Laxenburg, Austria}
\affil[4]{Center for Western Weather and Water Extremes, Scripps Institution of Oceanography, University of California San Diego, CA, USA}
\affil[5]{Institute of Industrial Science, The University of Tokyo, Kashiwa, Chiba, Japan}
\affil[6]{Department of AI and Future Studies, Korea Advanced Institute of Science and Technology, Korea}
\affil[7]{KAIST Institute for Climate-Environment-Energy, Korea Advanced Institute of Science and Technology, Korea}

\correspondingauthor{hexg@nus.edu.sg}

\renewcommand{\today}{}

\begin{abstract}

\section*{Abstract}

Robust water resources management at policy-relevant scales requires large ensembles of high-resolution global streamflow simulations, but river routing is too slow. The implicit kinematic wave, the usual choice, allows large time steps while staying stable. That same advantage blocks parallelization, however, because each cell needs the newly updated flow of its upstream neighbors, forcing a sequential sweep that leaves graphics processing units (GPUs) idle. Here we develop \textbf{SURGE} (\underline{\textbf{S}}calable \underline{\textbf{U}}pstream-decoupled \underline{\textbf{R}}outing on \underline{\textbf{G}}PU \underline{\textbf{E}}ngine) to break that sweep while keeping the implicit formulation. The kinematic wave is first-order hyperbolic, so flow changes travel downstream at finite speed and a stale upstream inflow is nearly right. This inspires the design of SURGE, which updates all cells at once and corrects the inflows by iteration. Although total computation rises, no cell waits for another, so thousands of GPU cores work in parallel and more than offset the added arithmetic, reducing wall-clock time. We test SURGE on river networks from 30 to 1 arc-minute resolution. We find that two to thirty iterations suffice to reproduce the serial solution over a year of daily discharge, with median Nash--Sutcliffe and Kling--Gupta efficiencies above 0.999 on large rivers. One GPU is 137 to 505 times faster than one CPU core, cutting a simulated year at 1 arc-minute from 34 hours to 15 minutes. Adding global reservoirs costs up to about 8\% more time without extra iterations. A standalone model driven by runoff, SURGE leverages surging GPU computing power to make high-resolution global streamflow ensembles affordable.

\end{abstract}

\begin{document}
\maketitle

\section*{Key Points}
\begin{itemize}
\setlength{\itemsep}{1pt}

\item We develop SURGE, a GPU-parallel river routing model that decouples each cell from upstream and updates the whole network at once
\item SURGE closely matches the serial solution on global river networks from 30 to 1 arc-minute, in two to thirty iterations
\item SURGE on one GPU is 137 to 505 times faster than one CPU core, cutting a simulated year at 1 arc-minute from 34 hours to 15 minutes

\end{itemize}

\section*{Plain Language Summary}

Hydrological models that trace water through the world's rivers are essential for forecasting floods and droughts and for planning water supply. Moving that water down the river network is called channel routing. In conventional routing models, water passes from each grid cell to the next in strict order, headwaters to river mouth. Because every cell must wait for the cells above it, these models run one cell at a time and cannot use the parallel power of a graphics processing unit (GPU). In our model SURGE, no cell waits. Each takes its neighbors' flow from the previous round, so all cells update together, and the round repeats a few times. Every round carries the flow one cell further downstream. A few rounds are enough on a coarse grid, where a flood wave crosses less than one cell per time step, and about 30 on the finest, where it crosses four or five. On a single GPU, SURGE routes a year of the global river network at 2-km resolution in about 15 minutes, against about 1.5 days on a single CPU core. SURGE can be attached to any model that produces runoff, making a large number of high-resolution streamflow simulations affordable.

\section*{1\hspace{1em}Introduction}

Rivers return on the order of 40{,}000~km$^3$ of freshwater from the continents to the ocean each year, roughly a third of the precipitation that falls on land, and they carry with it the heat, sediment and nutrients that shape freshwater and coastal ecosystems \citep{daitrenberth2002, okikanae2006, seitzinger2010news, vanvliet2011temp, xu2025sediment}. How much water they carry, and when, varies strongly between years and over the long term under both climate forcing \citep{gudmundsson2021trends} and human intervention \citep{grill2019freeflowing, douville2021water}, above all the regulation of flow by the world's dams and reservoirs \citep{lehner2011grand, veldkamp2018human, boulange2021dams}. Predicting that variation underpins flood forecasting \citep{alfieri2013glofas, hirabayashi2013flood, qiu2022stresstest, wang2024floodai}, drought and water-resource management \citep{wada2013drought, he2017california, yang2020drought, he2021policy, satoh2022timing}, and assessment of the terrestrial water cycle under a changing climate \citep{seubert2026discharge}. Global hydrological models (GHMs) produce these predictions by moving water from rainfall through the land surface and into the channels \citep{wood2011hyper, bierkens2015}, and it is the routing of water along the river network that turns a simulated runoff field into the discharge a gauge would record.

The computational demand of that calculation is rising from several directions at once. Robust hydroclimate assessment now calls for large ensembles of GHM simulations rather than a single run, because calibration, uncertainty quantification, and scenario analysis under intensifying hydroclimatic extremes each need many passes of the same model \citep{warszawski2014isimip, nearing2024flood, seubert2026discharge}. Policy-relevant applications call for finer grids, and every halving of the cell size multiplies the number of cells to be routed \citep{wood2011hyper}. Coupled Earth system models, in which the land surface exchanges water with the atmosphere and the ocean, have to cover the globe rather than a chosen region, so a routing scheme that is fast only on a regional domain does not serve them. Each of these directions multiplies either the number of runs or the number of cells, and in the last of them a global domain is a requirement rather than a choice.

Graphics processing units (GPUs) offer the hardware to meet that demand, but a GHM gains from them only to the extent that its computations can be carried out in parallel. Runoff generation can easily be parallelized because it does not need exchange between cells. Therefore, every grid cell is independent and the whole land surface can be simulated at once \citep{vonbloh2010parallel, stepanenko2022river}. River routing is different at its root. The water it moves obeys the shallow-water equations and travels along the river network in the downstream direction, so the discharge at a cell depends on the discharge of the cells that drain into it \citep{chow1988applied}. River routing therefore limits the throughput of a GHM on a GPU, and speeding it up is the key to accelerating the whole GHM simulation.

Many routing schemes have been developed for different settings, each balancing physical details against computational cost (Table~\ref{tab:routingfamilies}). They can be classified into hydrologic and hydraulic methods \citep{chow1988applied, shaad2018evolution, ogden2026nextgen}. Hydrologic methods prescribe a channel storage function or an arrival time of the inflow instead of solving a momentum equation \citep{chow1988applied}. The storage methods keep the water balance of each cell, in which the change in channel storage equals inflow minus outflow, and close it with a prescribed storage function, as in the Muskingum family \citep{cunge1969muskingum, ponce1978muskingum}. The response methods prescribe the response in time directly, as in the unit hydrograph and its river network convolutions \citep{liang1994vic, lohmann1996} or a travel time along the river network, and the water balance is then satisfied automatically, because the prescribed response only redistributes the inflow in time. Storage and response methods are both cheap, since each step needs only a few algebraic operations per cell, and both parallelize readily when the prescribed relation between the inflow and the outflow of a cell is linear. The routing equations of the whole river network then form one linear system, which can be solved for every cell at once at each time step, as in the Muskingum routing of RAPID \citep{david2011rapid}, or, where the coefficients do not change in time, precomputed and applied as a convolution, as in the unit hydrograph routing of VIC \citep{lohmann1996, pan2013inverse}. The downside of that linearity is a wave speed that does not rise with discharge. A flood wave then travels at the same speed as a low flow, so a simulation misestimates the timing and the height of the peak.

Hydraulic methods pay for physical fidelity with computation. Rather than prescribe the response of a cell, they solve an approximate form of the momentum equation together with the water balance, and the terms they retain set where they apply \citep{chow1988applied}. The kinematic wave keeps friction and gravity only, which makes it the cheapest of the family and suits channels where backwater is negligible \citep{lighthill1955kinematic}. The diffusive wave adds the pressure term and admits backwater on mild slopes, and the local-inertial equations restore the local acceleration to resolve floodplain inundation \citep{bates2010inertial, yamazaki2011camaflood}. Because the flow is computed rather than prescribed, the wave speed rises with discharge, the parameters that enter are physical ones, such as Manning roughness, bed slope, and channel geometry, rather than travel times fitted to a gauge, and the solution carries the depth and velocity on which in-stream temperature, sediment, and water-quality models can be built \citep{yearsley2012temperature}.

\begin{figure}[p]
    \centering
    \includegraphics[width=\linewidth]{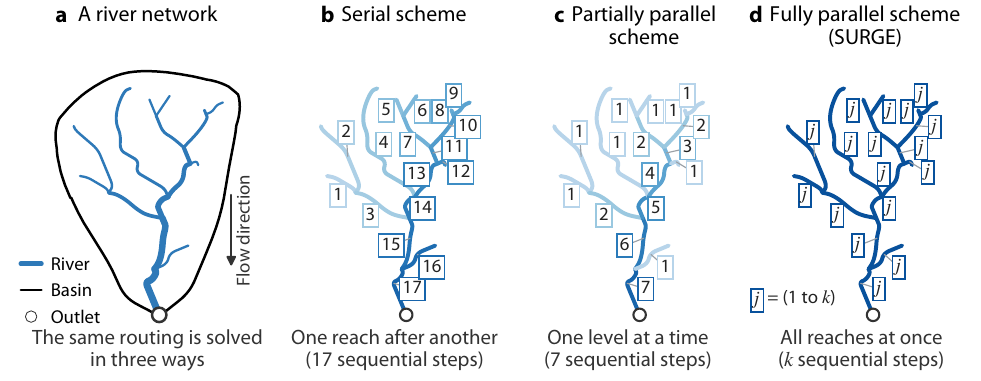}
    \caption{\textbf{Three ways to route one time step through the same river network.} Each reach is one routing unit, which Section~\ref{sec:schemes} calls a cell, and a sequential step is one round of computation that must finish before the next can begin. The boxes give the sequential step at which each reach is solved in \textbf{(b)}, its topological level in \textbf{(c)}, and in \textbf{(d)} the iteration $j$ in which it is updated, which is every one of the $k$ iterations. \textbf{(a)}~The river network, with the basin boundary, the outlet, and the direction of flow. \textbf{(b)}~The serial scheme solves one reach after another from the headwaters, so the time step takes 17 sequential steps. \textbf{(c)}~A partially parallel scheme solves all reaches of one topological level together, so the number of sequential steps equals the number of levels, here 7. \textbf{(d)}~SURGE updates every reach at once, so the time step takes $k$ sequential steps, one per iteration. Although SURGE does about $k$ times the arithmetic of one serial pass, no reach waits for another, so a GPU that updates them all together cuts the wall-clock time.}
    
    \label{fig:method}
\end{figure}

That fidelity comes from stepping the equations forward in time, either explicitly or implicitly \citep{chow1988applied}, and each choice has its own cost. The explicit forms update every cell at once \citep{li2013mosart, morales2021triton}, but to stay numerically stable they must take small time steps that shrink as the spatial resolution increases, to obey the Courant-Friedrichs-Lewy (CFL) condition. Refining the grid therefore costs twice, once in cells and once in time steps. The implicit forms escape that limit, since they are stable at any time step, so the step can be chosen for accuracy and for the application rather than forced down by the grid spacing. The downside is that every cell needs the newly updated flows of its upstream neighbors, which obliges them to be solved in upstream-to-downstream order (Figure~\ref{fig:method}a,b; \citealp{yoden2024diversion}). The property that makes the implicit scheme attractive is thus the same one that makes it sequential.

Efforts to parallelize implicit routing have therefore aimed at relaxing that order rather than removing it. Some models group the cells into topological levels by their distance from a headwater, counted in cells, and update each level at once (Figure~\ref{fig:method}c) \citep{wang2011parallel, liu2014layered, yang2024stream}. Others route independent sub-basins at the same time \citep{mizukami2016, mizukami2021, liu2023parallel}, or neglect the upstream influence beyond a set distance \citep{david2013influence, david2015parallel}. Neither relaxation lifts the limit. Grouping by level leaves the computation time proportional to the number of levels, which on a 1 arc-minute global river network is 4,696 (the number of cells along its longest flow path from a headwater to the outlet). Decomposing by basin removes that dependence but introduces another, because a large basin cannot be split without cutting the river network, so the largest basin sets the time \citep{mizukami2021}. Human water management further complicates this. Dams are the largest human alteration of river flow \citep{lehner2011grand, grill2019freeflowing}, and their outflow follows operating rules rather than the channel equation \citep{doll2003global, hanasaki2006reservoir}, so a faster scheme is only useful if it includes  reservoir operations (Table~\ref{tab:routingfamilies}).

Freeing the cells entirely requires a different strategy. A cell can be solved
before its upstream neighbor only by supplying an estimate of the inflow and
then correcting it, and each correction is another pass over the river network.
Iteration therefore multiplies the total arithmetic, which is why, on a single
processor, the serial order remains the cheapest route to the solution and
routing models stop there. Modern GPUs change that balance. Thousands of cores apply the same simple algebraic operation to every cell at once. Device memory is now large enough to hold the river network and the discharge arrays through all the iterations. Tensor frameworks such as PyTorch \citep{paszke2019pytorch} express a whole pass as array operations that run through CUDA. Extra arithmetic spread across all cells can then cost less wall-clock time than a short calculation walked down the network, a trade that was not worth making on the hardware of a decade ago. How many corrections such an iteration needs is then the deciding question. The physics suggests the answer is few. The kinematic wave is a first-order hyperbolic equation, so a change in the flow travels downstream at a finite speed and never upstream \citep{lighthill1955kinematic}, and within one time step it reaches only the few cells immediately below where it enters. Each cell therefore depends only on the cells upstream of it \citep{david2011rapid, small2013tree}. The implicit equations of all cells then form a lower-triangular system. Updating every cell from the values of the previous iteration is a nonlinear Jacobi iteration, a fixed-point iteration, on that system. The open question is whether such an iteration converges to the serial solution quickly enough to cut the overall runtime while keeping the time step that the implicit scheme allows.

Here we develop \textbf{SURGE} (\underline{\textbf{S}}calable \underline{\textbf{U}}pstream-decoupled \underline{\textbf{R}}outing on \underline{\textbf{G}}PU \underline{\textbf{E}}ngine), a standalone channel routing model that is driven by runoff and keeps the implicit kinematic wave, yet updates every cell of the river network at once (Figure~\ref{fig:method}d). The key idea is that a cell depends on the cells above it through a single term of the implicit difference. SURGE takes that term from the previous iteration instead of the updated value, which frees every cell to be solved at the same time. A fully parallel iteration on a GPU then advances the whole river network. Each iteration carries the newly computed flows one cell further downstream, so a few iterations come close to the serial solution. We evaluate SURGE on the complete global river network at five resolutions, from 30 arc-minutes down to 1 arc-minute. The rest of the paper is organized as follows. Section~\ref{sec:methods} presents the routing equations, the way SURGE solves them, and its convergence. Section~\ref{sec:design} describes the data and the experimental design. Section~\ref{sec:results} reports how closely SURGE matches the serial solution, how much faster it is, and how reservoirs affect both. Section~\ref{sec:discussion} discusses the implications and limitations, and Section~\ref{sec:conclusions} concludes.

\section*{2\hspace{1em}Methods}
\secanchor{2}{sec:methods}

SURGE routes river discharge with the kinematic wave, a model that hydrologists have used for decades. What is new in SURGE is the order of the calculation. Section~\ref{sec:schemes} shows that, once the inflow of a cell is known, routing that cell takes one scalar equation. Section~\ref{sec:jacobi} then shows how SURGE guesses the inflows, solves every cell at the same time, and repeats the calculation with better guesses. Section~\ref{sec:courant} shows that the repetition gives the same answer as routing the cells one after another, and how quickly it gets there. Section~\ref{sec:reservoirs} adds reservoirs. The GPU implementation is described with the experiments in Section~\ref{sec:experiments}.

\subsection*{2.1\hspace{0.5em}Foundations of SURGE: the implicit kinematic wave}
\secanchor{2.1}{sec:schemes}

\begin{figure}[p]
    \centering
    \includegraphics[width=\linewidth]{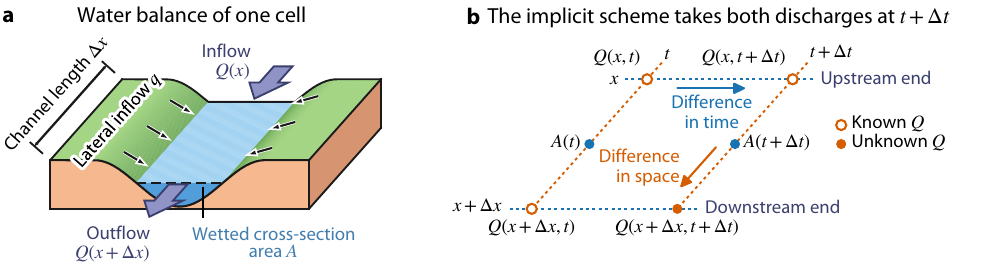}
    \caption{\textbf{Water balance of one cell and the implicit scheme.} \textbf{(a)}~A cell between $x$ and $x+\Delta x$ gains water from upstream and from the land and loses water downstream. \textbf{(b)}~Four discharges sit at the corners of the cell in distance and time. The implicit scheme uses the two at the end of the time step, $t+\Delta t$.}
    \label{fig:discretisation}
\end{figure}

SURGE solves the kinematic-wave approximation of the Saint-Venant equations \citep{lighthill1955kinematic, chow1988applied}. The approximation describes a flood wave through conservation of mass in the channel together with a simplified momentum balance, and it reduces the routing of a whole river to a sequence of local updates. To perform those updates numerically, we divide each river into cells and route water through them in routing time steps. Take one cell that spans the distance from $x$ to $x+\Delta x$ along the channel, and one time step from $t$ to $t+\Delta t$ (Figure~\ref{fig:discretisation}a). Over that step the water stored in the cell changes by what enters at $x$, minus what leaves at $x+\Delta x$, plus the lateral inflow from the land. Per unit time, this water balance can be written as
\begingroup\setlength{\fboxsep}{0pt}\postdisplaypenalty=10000
\begin{equation}
\eqnmarkbox[NavyBlue]{store}{\left[A(t+\Delta t)-A(t)\right]\frac{\Delta x}{\Delta t}}
= \eqnmarkbox[OliveGreen]{qin}{\vphantom{\frac{\Delta x}{\Delta t}}Q(x,t+\Delta t)}
- \eqnmarkbox[WildStrawberry]{qout}{\vphantom{\frac{\Delta x}{\Delta t}}Q(x+\Delta x,t+\Delta t)}
+ \eqnmarkbox[Mahogany]{qlat}{\vphantom{\frac{\Delta x}{\Delta t}}q\,\Delta x} .
\label{eq:reachbalance}
\end{equation}
\endgroup
\annotate[yshift=-0.5em]{below,left}{store}{change in storage}
\annotate[yshift=-0.5em]{below}{qin}{inflow}
\annotate[yshift=-0.5em]{below}{qout}{outflow}
\annotate[yshift=-0.5em]{below,right}{qlat}{lateral inflow}

\vspace{0.35em}
\noindent Here, $A$ [m$^2$] is the wetted cross-sectional area of the channel, $Q$ [\ms] is discharge, $q$ [m$^2$\,s$^{-1}$] is the lateral inflow per unit channel length, $\Delta x$ [m] is the length of the cell, and $\Delta t$ [s] is the routing time step. Equation~\eqref{eq:reachbalance} assumes that the cross-section does not change along the cell and that $q$ is constant along the cell and through the time step. Supplementary Note~\ref{sn:1} derives it from the integral form of the balance.

Writing the balance with the discharges at the end of the time step is one of two possible choices. Four discharges are available, one at each corner of the cell in distance and time (Figure~\ref{fig:discretisation}b). The two at the start of the step, $Q(x,t)$ and $Q(x+\Delta x,t)$, carry over from the previous step and are known. The two at the end of the step, $Q(x,t+\Delta t)$ and $Q(x+\Delta x,t+\Delta t)$, have not been computed yet. An explicit scheme evaluates the fluxes at the start of the step. It is simple, but it is stable only when a wave crosses less than one cell per time step, so the time step must shrink as the grid is refined \citep{chow1988applied}. An implicit scheme evaluates them at the end of the step, as Equation~\eqref{eq:reachbalance} does. It is stable at any time step \citep{chow1988applied}, and SURGE keeps this property, as do LISFLOOD, CWatM, and wflow \citep{vanderknijff2010lisflood, burek2020cwatm, vanverseveld2024wflow}.

The price of the implicit choice is that the inflow $Q(x,t+\Delta t)$ is the outflow of the cell immediately upstream, computed in the same step. Once that upstream cell has been solved, the inflow is available, and the cell in hand has only its own outflow left to find. Figure~\ref{fig:discretisation}b marks the inflow as known on this basis and the outflow as the single unknown of the cell.

Even with the inflow supplied, Equation~\eqref{eq:reachbalance} still holds two unknowns, the end-of-step area $A(t+\Delta t)$ and the outflow $Q(x+\Delta x,t+\Delta t)$, so a second relation between area and discharge is needed. We use the empirical relation from Manning's formula, $Q = n^{-1} A\,(A/P)^{2/3} S_f^{1/2}$, with Manning roughness $n$ [s\,m$^{-1/3}$], wetted perimeter $P$ [m] and friction slope $S_f$ [-]. Setting $S_f = S_0$, the bed slope [-] (the kinematic-wave approximation, which holds where gravity and friction dominate the momentum balance), and solving for $A$ gives a power law,
\begin{equation}
A = \alpha Q^{\beta}, \qquad \alpha = \left(\frac{n P^{2/3}}{\sqrt{S_0}}\right)^{\beta}, \qquad \beta = \frac{3}{5} .
\label{eq:kinematic}
\end{equation}
The exponent $\beta$ [-] equals $3/5$ when the wetted perimeter $P$ is held fixed over a time step, and $\alpha$ [m$^{1/5}$\,s$^{3/5}$] carries the units that make Equation~\eqref{eq:kinematic} consistent.

With this relation in hand, the balance reduces to one equation per cell. Replace both areas in Equation~\eqref{eq:reachbalance} by $A=\alpha Q^{\beta}$, take the start-of-step area from the outflow $Q(x+\Delta x,t)$, multiply by $\Delta t/\Delta x$, and move the unknown to the left. The result is
\begin{equation}
Q(x{+}\Delta x,t{+}\Delta t)\,\frac{\Delta t}{\Delta x} + \alpha \left[Q(x{+}\Delta x,t{+}\Delta t)\right]^{\beta} = b ,
\label{eq:cellscalar}
\end{equation}
where the right-hand side $b$ [m$^2$] collects the terms that can be evaluated before the cell is solved,
\begin{equation}
b = Q(x,t{+}\Delta t)\,\frac{\Delta t}{\Delta x} + \alpha \left[Q(x{+}\Delta x,t)\right]^{\beta} + q\,\Delta t .
\label{eq:bterm}
\end{equation}
Each of the three terms comes from outside the current solve. The storage term $\alpha[Q(x{+}\Delta x,t)]^{\beta}$ uses the outflow that the cell carried at the end of the previous time step. The lateral inflow $q\,\Delta t$ comes from the runoff forcing. The inflow term $Q(x,t{+}\Delta t)\,\Delta t/\Delta x$ is supplied by the cell upstream. None of them depends on the outflow that the cell is about to compute, so $b$ is a number by the time Equation~\eqref{eq:cellscalar} is solved, and the outflow is the only unknown left in it. Because the left side rises steadily with the outflow,  Equation~\eqref{eq:cellscalar} has exactly one solution. We find it with Newton's method \citep{chow1988applied}, as set out in Algorithm~\ref{alg:jacobi}.

This form also shows where the cells depend on one another. Two of the three terms in Equation~\eqref{eq:bterm} are local to the cell. The storage term is built from the discharge that the cell itself carried at the previous time step, and the lateral inflow is read from the forcing, so both are fixed before the step begins. The inflow term is not. It is the outflow of the cell upstream at the same instant $t+\Delta t$, a quantity that the upstream cell is computing in the same step. One number therefore ties each cell to the rest of the river network, and everything else the cell needs is already in hand.

Serial routing solves the cells in order from the headwaters to the outlet, so that each cell finds that number ready. The ordering is what prevents a computer from solving the cells together (Figure~\ref{fig:method}b). The only way to solve a cell before its upstream neighbor is to supply an estimate of the inflow and then correct it, and a correction means passing over the river network again. Each pass costs about as much arithmetic as the whole serial sweep, so on a single processor no estimate pays for itself, and the serial ordering stays the cheapest route to the solution. Earlier models stop here. SURGE accepts the added arithmetic and removes its cost by running each pass on a GPU, which updates all cells at the same time. The next section shows how.

\subsection*{2.2\hspace{0.5em}How SURGE solves the implicit equations in parallel}
\secanchor{2.2}{sec:jacobi}

The physics of the kinematic wave explains why the cells do not have to wait for one another. Letting $\Delta x$ and $\Delta t$ shrink to zero in Equation~\eqref{eq:reachbalance} returns the water balance to its differential form, $\partial A/\partial t + \partial Q/\partial x = q$. Equation~\eqref{eq:kinematic} makes the discharge a function of the area alone, so the chain rule turns $\partial Q/\partial x$ into $(\mathrm{d}Q/\mathrm{d}A)\,\partial A/\partial x$ and the water balance becomes
\begin{equation}
\frac{\partial A}{\partial t} + \frac{\mathrm{d}Q}{\mathrm{d}A}\,\frac{\partial A}{\partial x} = q .
\label{eq:kwpde}
\end{equation}
This is a first-order hyperbolic equation in which a change in the flow moves downstream at the finite speed $\mathrm{d}Q/\mathrm{d}A$ [m\,s$^{-1}$] and never moves upstream \citep{lighthill1955kinematic}.

A finite speed limits how far a change can travel within one time step. Over one time step $\Delta t$, it covers only about $(\mathrm{d}Q/\mathrm{d}A)\,\Delta t$ of channel, which is a few cells at most for the time steps used here. The inflow of a cell can therefore move between $t$ and $t+\Delta t$ only by what reaches the cell from that short stretch of channel immediately above it. Everything further upstream lies too far away to influence the inflow within the step. The end-of-step inflow $Q(x,t+\Delta t)$ is thus close to the start-of-step value $Q(x,t)$, which the cell already holds from the previous step. That value is a reasonable first guess, and the guess can be corrected afterward. This is the core of SURGE. We guess every inflow, solve all cells at once with the guess, and use the new outflows as better guesses.

We turn this idea into a fixed-point iteration, a numerical procedure that feeds its own output back in as the next input. In hydrologic terms, it is the same as guessing the discharge at a river gauge, routing the water, comparing the routed result with the guess, and trying again. The hyperbolic character of Equation~\eqref{eq:kwpde} is what makes the procedure converge quickly, because each pass carries a corrected inflow one cell further downstream, the same direction that the flood wave itself travels. Each cell starts from the discharge it carried at the start of the step,
\begin{equation}
Q^{(0)}(x,t{+}\Delta t) = Q(x,t) ,
\label{eq:jacobiinit}
\end{equation}
a value it already holds. In iteration $j=1,2,\dots,k$, every cell evaluates the right-hand side of Equation~\eqref{eq:bterm} with the outflows that its upstream neighbors produced in iteration $j-1$,
\begin{equation}
b^{(j)} = Q^{(j-1)}(x,t{+}\Delta t)\,\frac{\Delta t}{\Delta x} + \alpha \left[Q(x{+}\Delta x,t)\right]^{\beta} + q\,\Delta t ,
\label{eq:bjacobi}
\end{equation}
and then solves its own scalar equation, Equation~\eqref{eq:cellscalar}, with that right-hand side,
\begin{equation}
Q^{(j)}(x{+}\Delta x,t{+}\Delta t)\,\frac{\Delta t}{\Delta x} + \alpha \left[Q^{(j)}(x{+}\Delta x,t{+}\Delta t)\right]^{\beta} = b^{(j)} .
\label{eq:jacobiround}
\end{equation}
Only the inflow term changes from one iteration to the next. The storage term and the lateral inflow keep their start-of-step values. Every $b^{(j)}$ is complete before iteration $j$ begins, so all cells of the river network are solved together. We stop after $k$ iterations and take $Q^{(k)}(x{+}\Delta x,t{+}\Delta t)$ as the outflow of the cell for this time step. Algorithm~\ref{alg:jacobi} lists one routing step.

\begin{figure}[p]
    \centering
    \includegraphics[width=\linewidth]{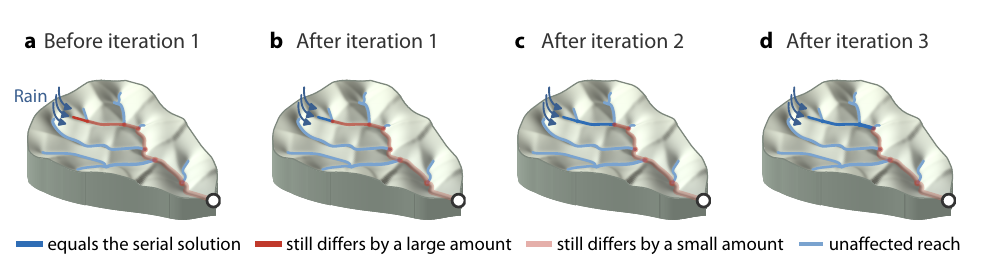}
    \caption{\textbf{How SURGE passes new information downstream.} Rain falls on one headwater reach of the river network of Figure~\ref{fig:method} (drawn here as a watershed in three dimensions) and each panel shows the network after one further iteration within the same time step. \textbf{(a)}~Before the first iteration every inflow is stale, so the whole path to the outlet differs from the serial solution. \textbf{(b--d)}~Each iteration makes one more reach along that path equal to the serial solution, while the reaches below it keep the error they had, which falls off along the path because every reach passes on only part of the change in its inflow. At a Courant number of 1, the error roughly halves from one reach to the next (see Section~\ref{sec:courant} for details). Reaches that the rain does not reach are unaffected.}
    \label{fig:isometric}
\end{figure}

To see how the iteration works on a river network, Figure~\ref{fig:isometric} illustrates a hypothetical single rain event on a headwater cell. In iteration 1, the headwater cell receives the new runoff and gets the right outflow, because it has no cell upstream. The cell below it still uses a stale inflow, so it is wrong. In iteration 2, that cell receives the corrected outflow and gets the right answer, and the error moves one cell further down. Each iteration therefore moves the correct information one cell downstream. At the same time, the size of the error falls, since a change in the inflow of a cell passes only part of itself on to its outflow. Section~\ref{sec:courant} states both results precisely.

The iteration is not free, however. One iteration is a full pass over all cells, so $k$ iterations do about $k$ times the arithmetic of one serial pass. What changes is the number of sequential steps that must wait for one another. Even the partially parallel scheme has as many steps as cells on the longest path to the outlet (Figure~\ref{fig:method}c). SURGE has $k$ steps, and in each step the cells are independent (Figure~\ref{fig:method}d). If $k$ can be kept small, the steps that remain are few enough that a GPU, which runs thousands of cells at once, finishes sooner than a CPU that works through the cells one by one. On a CPU, the same extra arithmetic would make the scheme slower. This is why earlier models stay with the serial scheme and why SURGE is a method for the GPU.

The pattern will look familiar to readers of numerical linear algebra. Equation~\eqref{eq:jacobiround} solves the same set of cell equations as the serial scheme. The serial scheme uses each new outflow as soon as it is available, which is the Gauss-Seidel ordering, and SURGE waits for the whole pass to finish before using any of them, which is the Jacobi ordering. Jacobi is slower per sweep but is far easier to parallelize.

\subsection*{2.3\hspace{0.5em}Why SURGE converges to the serial solution}
\secanchor{2.3}{sec:courant}

This section answers two questions about the iteration of Section~\ref{sec:jacobi}. Does it reach the solution of the serial scheme, and how close is it after only a few iterations? We take the questions in that order.

We start with the first. The topological level of a cell is the number of cells on the longest chain upstream of it, counting the cell itself, so headwater cells are at level 1 (Figure~\ref{fig:method}c). A headwater cell has no cell upstream, so its inflow is zero in both schemes, and iteration 1 already gives the same outflow as the serial scheme. A level-2 cell has only headwater cells upstream. In iteration 2, it receives their exact outflows, so it too matches the serial scheme. By induction, after iteration $j$, every cell at level $j$ or below equals the serial solution. Because a river network does not have any loops, its number of levels $L$ is finite, and after $k=L$ iterations every cell equals the serial solution. In other words, SURGE with $L$ iterations is the serial scheme, evaluated in a different order.

\begin{figure}[p]
    \centering
    \includegraphics[width=\linewidth]{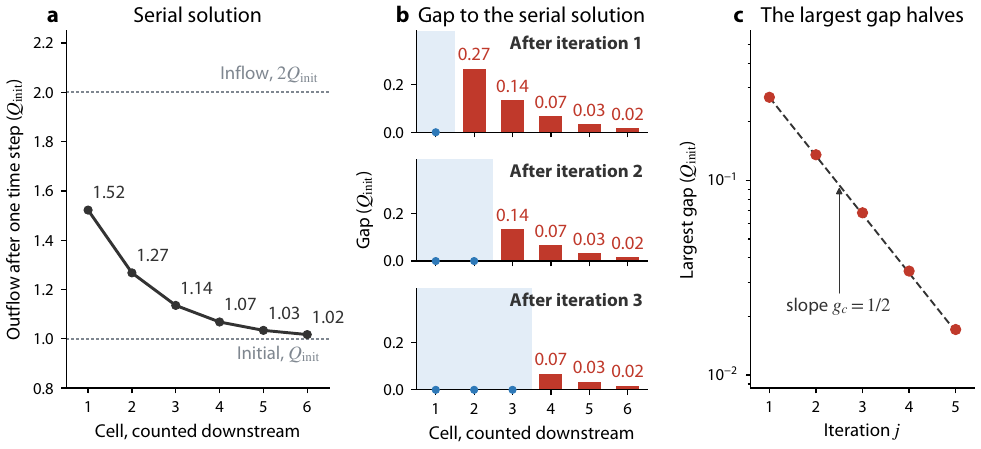}
    \caption{\textbf{How SURGE closes the gap to the serial solution.} The inflow of the first cell steps from $Q_{\mathrm{init}}$ to $2Q_{\mathrm{init}}$ on a chain of six cells, with no lateral inflow and a Courant number of 1. \textbf{(a)}~The serial solution after one time step. Most of the change stays within the first few cells. \textbf{(b)}~The gap between SURGE and the serial solution after iterations 1 to 3. A cell keeps its full gap until the correction reaches it and then equals the serial solution exactly, so the converged region (blue) grows by one cell per iteration while the bars beyond it stay as they are. \textbf{(c)}~The largest remaining gap is the first bar outside the converged region. Because the bars roughly halve from one cell to the next, that gap roughly halves with each iteration.}
    \label{fig:attenuation}
\end{figure}

Finite termination also explains why we can stop early to save computing time. The result above does not say that fewer than $L$ passes are enough, but Equation~\eqref{eq:kwpde} suggests it. In one time step, most of the change in the flow stays within the first few cells below where it enters (Figure~\ref{fig:attenuation}a). The rest of this section quantifies how fast the leftover error fades.

To measure how close the iteration is before it ends, let $e_c^{(j)}$ be the error of cell $c$ after iteration $j$, defined as the outflow $Q^{(j)}(x{+}\Delta x,t{+}\Delta t)$ minus the serial outflow. In Equation~\eqref{eq:bjacobi}, only the inflow term can be wrong, and the inflow of a cell is the sum of the outflows of the cells that drain into it, so the inflow error is the sum of their errors. How much of that inflow error reaches the outflow depends on how the cell responds to its inflow. With storage and lateral inflow fixed, the outflow of Equation~\eqref{eq:cellscalar} is a function of the inflow alone,
\begin{equation}
Q(x{+}\Delta x,t{+}\Delta t) = F\!\left(Q(x,t{+}\Delta t)\right) .
\label{eq:outflowfunction}
\end{equation}
The function $F$ has no closed form, because evaluating it means solving Equation~\eqref{eq:cellscalar}. It is curved, since $\beta\neq 1$. For a small error, we can replace the curve by its tangent at the operating point, and the outflow error becomes the inflow error multiplied by the slope. This gives
\begin{equation}
e^{(j)}_c \simeq g_c \sum_{u \in \mathrm{up}(c)} e^{(j-1)}_u ,
\label{eq:errorrecursion}
\end{equation}
where $u$ runs over $\mathrm{up}(c)$, the cells that drain into $c$, and the gain $g_c$ [-] is the slope of $F$,
\begin{equation}
g_c = F'\!\left(Q(x,t{+}\Delta t)\right) = \frac{\partial Q(x{+}\Delta x,t{+}\Delta t)}{\partial Q(x,t{+}\Delta t)} .
\label{eq:gaindef}
\end{equation}
$g_c$ has a simple physical meaning. It is the share of an extra unit of inflow that leaves the cell within the same time step. The rest is stored in the cell. In other words, every iteration moves the error one cell downstream and multiplies it by $g_c$.

Equation~\eqref{eq:gaindef} defines the gain but does not yet give its value. Because Equation~\eqref{eq:cellscalar} holds for every inflow, we can differentiate it with respect to the inflow, keeping the start-of-step discharge and the lateral inflow fixed. This gives
\begin{equation}
\left(\frac{\Delta t}{\Delta x} + \alpha\beta\,Q^{\beta-1}\right) g_c = \frac{\Delta t}{\Delta x} .
\label{eq:gainimplicit}
\end{equation}
Here and below, to keep the notation compact, we write $Q$ for the outflow $Q(x{+}\Delta x,t{+}\Delta t)$. Because Equation~\eqref{eq:gainimplicit} is linear in $g_c$, $g_c$ can be derived in closed form as
\begin{equation}
g_c = \frac{\Delta t / \Delta x}{\Delta t/\Delta x + \alpha \beta Q^{\beta - 1}} .
\label{eq:gain1}
\end{equation}
The term $\alpha\beta Q^{\beta-1}$ is $\mathrm{d}A/\mathrm{d}Q$ from Equation~\eqref{eq:kinematic}. Its inverse is the speed at which a change in discharge travels down the channel, the kinematic wave speed $c_k$ [m\,s$^{-1}$],
\begin{equation}
c_k = \frac{\mathrm{d}Q}{\mathrm{d}A} = \frac{1}{\alpha\beta\,Q^{\beta-1}} ,
\label{eq:wavespeed}
\end{equation}
which is the same speed that appears in Equation~\eqref{eq:kwpde}. Dividing the top and bottom of Equation~\eqref{eq:gain1} by $\alpha\beta Q^{\beta-1}$ and writing $\Cr = c_k\,\Delta t/\Delta x$ [-] for the number of cells the wave crosses in one time step, the Courant number, gives
\begin{equation}
g_c = \frac{\Cr}{1+\Cr} < 1 .
\label{eq:gain}
\end{equation}
Equation~\eqref{eq:gain} implies that the gain depends on the Courant number alone, and the bound $g_c<1$ holds for any channel in which the stored water rises with the discharge, not only under Manning's formula (Supplementary Note~\ref{sn:3}). It equals one half when the wave crosses exactly one cell per time step, $\Cr=1$ (Figure~\ref{fig:attenuation}), and it is smaller when the wave crosses less than one cell. A fast, deep river with a large $\Cr$ has a gain near one and converges more slowly, and a slow, shallow river converges quickly.

Equation~\eqref{eq:errorrecursion} also gives the rate at which the leftover error fades. Each iteration moves the error one cell downstream and multiplies it by the gain, so after $k$ iterations an error that started at size $e_0$ has shrunk to about $g_c^{k}\,e_0$. At $\Cr=1$, the gain is $1/2$, so every iteration roughly halves the largest error, as Figure~\ref{fig:attenuation}c shows. To bring the error below a fraction $\varepsilon$ of its initial size, SURGE needs about
\begin{equation}
J \approx \frac{\ln\varepsilon}{\ln g_c}
\label{eq:iterations}
\end{equation}
iterations. In this estimate, $J$ depends on the gain and not on the number of cells in the river network. However, two points need to be noted. The gain varies from cell to cell with its Courant number, so $g_c^{k}$ is a scale and not a strict bound. In addition, where rivers join, the errors arriving from each branch add, so the largest errors collect on the long mainstems, where $\Cr$ is highest.

These results carry a practical advantage, because none of them places a condition on $\Delta t$. The iteration reaches the serial solution after $L$ passes whatever $\Delta t$ is, and $g_c < 1$ at every Courant number, so SURGE is not constrained by the stability limit, unlike the explicit scheme \citep{courant1928cfl, chow1988applied}. The downside, though, still follows the time step. A shorter step lowers $\Cr$ and therefore lowers the number of iterations per step, but a simulated day then needs more steps.

Finally, the convergence argument rests on a limitation that SURGE inherits from the kinematic wave. Because the pressure-gradient term is dropped, water can only flow downstream, and a high water level downstream cannot slow the flow upstream. SURGE therefore does not represent backwater, tidal influence, or flow in very flat rivers. The serial kinematic-wave scheme has the same limit, so the parallel iteration does not add it. The limit does matter for the iteration, because finite termination relies on information moving in one direction only. A scheme with a pressure term, such as a local inertial formulation, sends information both ways and needs a different convergence argument. We discuss this extension in Section~\ref{sec:discussion}.

\subsection*{2.4\hspace{0.5em}Reservoir operation in SURGE}
\secanchor{2.4}{sec:reservoirs}

A managed reservoir does not follow the kinematic wave. Its outflow is determined by reservoir objectives, usually formulated as a function of the stored volume and the inflow. At a reservoir cell $r$, we therefore replace Equation~\eqref{eq:cellscalar} by a release $R_r(t{+}\Delta t)$ [\ms] found in two steps. A storage-based rule adapted from \citet{hanasaki2006reservoir} gives the rule release $\hat{R}_r(t{+}\Delta t)$ [\ms]. The release $R_r(t{+}\Delta t)$ is this rule release bounded by the water available in the reservoir (Equations~\eqref{eq:resmin}--\eqref{eq:resclip}). The rule release scales the long-term mean release $\overline{R}_r$ [\ms] by the reservoir storage $V_r(t)$ [m$^3$] held at the start of the step, relative to a target fill $\gamma\,V_r^{\max}$,
\begin{equation}
\hat{R}_r(t{+}\Delta t) = \frac{V_r(t)}{\gamma\,V_r^{\max}}\,\overline{R}_r ,
\label{eq:release}
\end{equation}
where $V_r^{\max}$ [m$^3$] is the maximum storage capacity and $\gamma = 0.85$ [-] is the target fill fraction. We adapt the original scheme in two ways. We evaluate the storage ratio at every routing step and not once per operational year, and we use one rule for all reservoirs and not separate rules for irrigation and other uses \citep{hanasaki2006reservoir}. A simple rule is enough here, because this study tests parallel routing and not reservoir operation \citep{gutenson2020comparison}.

The above reservoir operation rules know nothing about how much water is available. The reservoir storage cannot fall below zero or rise above $V_r^{\max}$ within a step, and these two conditions bound the release. With the reservoir inflow $I_r(t{+}\Delta t)$ [\ms], the release cannot be smaller than
\begin{equation}
R^{\min}_r(t{+}\Delta t) = \max\!\left(0,\; \frac{V_r(t) + I_r(t{+}\Delta t)\,\Delta t - V_r^{\max}}{\Delta t}\right) ,
\label{eq:resmin}
\end{equation}
which is what the reservoir must pass on to avoid overtopping, and it cannot be larger than
\begin{equation}
R^{\max}_r(t{+}\Delta t) = \frac{V_r(t)}{\Delta t} + I_r(t{+}\Delta t) ,
\label{eq:resmax}
\end{equation}
which is all the water the reservoir holds during the step. The inflow adds the outflows $Q_u$ of the cells $u$ in $\mathrm{up}(r)$ that drain into the reservoir cell and the lateral inflow of the cell itself,
\begin{equation}
I_r(t{+}\Delta t) = \sum_{u \in \mathrm{up}(r)} Q_u(t{+}\Delta t) + q_r\,\Delta x_r ,
\label{eq:resinflow}
\end{equation}
with $q_r$ [m$^2$\,s$^{-1}$] and $\Delta x_r$ [m] the lateral inflow per unit length and the length of the reservoir cell. The release is the rule release clipped to the two bounds
\begin{equation}
R_r(t{+}\Delta t) = \min\!\left(\max\!\left(\hat{R}_r(t{+}\Delta t),\; R^{\min}_r(t{+}\Delta t)\right),\; R^{\max}_r(t{+}\Delta t)\right) .
\label{eq:resclip}
\end{equation}
With mass balance, we can update the reservoir storage once per step,
\begin{equation}
V_r(t{+}\Delta t) = V_r(t) + \left(I_r(t{+}\Delta t) - R_r(t{+}\Delta t)\right)\Delta t .
\label{eq:resstorage}
\end{equation}
Since the release is bounded first, the reservoir storage stays between empty and full. The capacity $V_r^{\max}$, the mean release $\overline{R}_r$, and the initial storage $V_r(t_0)$ come from the reservoir data of Section~\ref{sec:data}.

Because the release depends on the inflow, a reservoir cell is not a prescribed
outflow, and we must check that it does not spoil the iteration described in Section \ref{sec:jacobi}. The storage $V_r(t)$ is fixed during all iterations of a step, so the release changes between
iterations only through $I_r$. The convergence argument of
Section~\ref{sec:courant} therefore applies to reservoir cells in both of its
parts. A reservoir cell at level $j$ has all its upstream cells at lower levels,
so by iteration $j$ it receives the serial inflow and, with the same storage, the
serial release, so the match to the serial solution is preserved. Errors are not amplified either. If $I_r$ changes by $\Delta I_r$ between two iterations, the rule release does not change, and each bound changes by at most $\left|\Delta I_r\right|$. Clipping with a maximum and a minimum cannot enlarge a change, so
\begin{equation}
\left|\Delta R_r\right| \le \left|\Delta I_r\right| .
\label{eq:reslipschitz}
\end{equation}
In terms of Equation~\eqref{eq:errorrecursion}, the gain of a reservoir cell is 0 when the rule release sits between the bounds, which removes the error, and 1 when a bound is active, which passes it on unchanged. It is never larger than 1. The cells below the reservoir then shrink the error as in Section~\ref{sec:courant}.

\section*{3\hspace{1em}Data and experimental design}
\secanchor{3}{sec:design}

This section describes the river networks, forcing and reservoir data (Section~\ref{sec:data}), the experiments and compute configurations (Section~\ref{sec:experiments}), and the metrics that we use to compare SURGE with the serial solution (Section~\ref{sec:metrics}).

\subsection*{3.1\hspace{0.5em}Data}
\secanchor{3.1}{sec:data}

Our experiments use the complete global river network at five spatial resolutions, from 30 arc-minutes down to 1 arc-minute. The cell size ranges from about 55 km to about 2 km at the equator. Table~\ref{tab:data} lists the flow-direction maps, the runoff forcing, and the reservoir data. We obtain the 30 and 15 arc-minute river networks from the 5 arc-minute map by iterative hydrography upscaling \citep{eilander2021}. All five river networks are gridded, but SURGE can also route vector river networks such as MERIT-Basins \citep{lin2019grades}, because it needs only the downstream neighbor of each cell or river reach (Figure~\ref{fig:method}a).

All five resolutions share the same channel geometry and the same routing time step (Table~\ref{tab:app_parameters}). We use a time step of $4{,}320$~s, a sub-daily step that other global routing models also use, such as PCR-GLOBWB 2 \citep{sutanudjaja2018pcrglobwb} and CWatM \citep{burek2020cwatm}. SURGE is stable at any time step (Section~\ref{sec:courant}), so the time step does not limit stability. The time step, however, does affect the accuracy and the computational cost, and, through the Courant number $\Cr$, it also sets how fast the iteration converges, because the gain $g_c$ depends only on $\Cr$ (Equation~\eqref{eq:gain}). To test this choice, we also run the 5 and 1 arc-minute river networks at time steps of $8{,}640$ and $21{,}600$~s (Table~\ref{tab:experiments}).

We take the runoff for 2010 from the Community Water Model (CWatM) \citep{burek2020cwatm}, a global hydrological model, as simulated in the historical experiment of phase 3a of the Inter-Sectoral Impact Model Intercomparison Project (ISIMIP3a) \citep{warszawski2014isimip} under the GSWP3--W5E5 climate forcing \citep{cucchi2020wfde5, lange2021w5e5}. The runoff input is a daily mean flux $R_{\mathrm{runoff}}$ [mm\,s$^{-1}$] on a 30 arc-minute grid, and every routing cell takes the value of the 30 arc-minute cell that contains it. All five river networks therefore have the same runoff field, and the comparison isolates the effect of river network discretization. The runoff enters each cell as the lateral inflow $q$ of Equation~\eqref{eq:bterm} through $q = R_{\mathrm{runoff}}\,A_{\mathrm{cell}}/(1000\,\Delta x)$, with cell area $A_{\mathrm{cell}}$ [m$^2$] and channel length $\Delta x$ [m], and it stays constant across the 20 routing time steps of each day. This daily runoff drives the experiments that measure the match to the serial solution. 

For reservoirs, we snap each dam of the Global Reservoir and Dam (GRanD) database to the largest channel within a $5\times5$-cell window around its GRanD coordinates. We measure channel size by the kinematic coefficient $\alpha$ of Equation~\eqref{eq:kinematic}, which grows with channel width. Dams that share a snapped cell are merged by summing their capacities and mean releases. This leaves 6{,}501, 6{,}966 and 7{,}270 reservoir cells at 5, 3 and 1 arc-minute. The capacity $V_r^{\max}$ is the GRanD reservoir capacity. The mean release $\overline{R}_r$ is the GRanD long-term mean discharge or, where that is not available, the capacity drained over one year. Storage starts at 60\% of capacity, a neutral value between empty and the target fill fraction $\gamma$.

\subsection*{3.2\hspace{0.5em}Experimental design}
\secanchor{3.2}{sec:experiments}

Our experiments are designed to address three questions. Section~\ref{sec:globalrunoff} reports how closely SURGE matches the serial solution. Section~\ref{sec:speedup} reports how much faster SURGE is than serial routing. Section~\ref{sec:reservoirresults} reports how reservoir operation affects the speed and the match to the serial solution.

To answer them, we compare four compute configurations (Table~\ref{tab:schemes}). CPU-serial computes the cells one at a time from the headwaters down (Figure~\ref{fig:method}b) and provides the reference solution. It solves the same discretized equations in the order of the river network, so the differences reported here measure how closely SURGE reproduces those equations, not how well the kinematic wave reproduces observed discharge. GPU-ordered runs the partially parallel scheme (Figure~\ref{fig:method}c), which computes all cells of one topological level together (Section~\ref{sec:courant}) and therefore reproduces the serial solution on the GPU. CPU-parallel and SURGE run the fully parallel scheme (Figure~\ref{fig:method}d) on CPU cores and on the GPU, respectively. Table~\ref{tab:experiments} gives the river network, forcing, and comparison of each experiment.

All parallel configurations are written in PyTorch 2.6 \citep{paszke2019pytorch}, and SURGE runs with CUDA 11.8 and the TorchInductor backend. The cells of the river network are stored in flat arrays. The inflow of every cell in Equation~\eqref{eq:bjacobi} is one gather and sum of upstream outflows over the list of river links, and the Newton solve of Equation~\eqref{eq:jacobiround} runs on all cells at once. One iteration is therefore a small number of array operations over the whole river network, and a routing step consists of $k$ such iterations (Algorithm~\ref{alg:jacobi}).

\subsection*{3.3\hspace{0.5em}Evaluation metrics}
\secanchor{3.3}{sec:metrics}

We quantify the agreement between two solutions of the same discretized equations with standard hydrologic scores, computed separately for each cell. For a given cell and day $t$, let $Q_t$ be the discharge of the reference configuration and $\hat{Q}_t$ the discharge of the configuration under test. The reference is CPU-serial and the configuration under test is SURGE unless stated otherwise, and Table~\ref{tab:experiments} gives the pairing for each experiment. The Nash-Sutcliffe efficiency (NSE) \citep{nash1970} is
\begin{equation}
\mathrm{NSE} = 1-\frac{\sum_{t}\left(\hat Q_{t}-Q_{t}\right)^2}{\sum_{t}\left(Q_{t}-\overline{Q}\right)^2},
\label{eq:nse}
\end{equation}
where $\overline{Q}$ [\ms] is the annual mean of the reference discharge at that cell.

The Kling-Gupta efficiency (KGE) \citep{gupta2009kge} combines correlation, variability, and mean bias into one score,
\begin{equation}
\mathrm{KGE} = 1-\sqrt{\left(\rho-1\right)^2+\left(\frac{\sigma_{\hat Q}}{\sigma_{Q}}-1\right)^2+\left(\frac{\overline{\hat Q}}{\overline{Q}}-1\right)^2},
\label{eq:kge}
\end{equation}
where $\rho$ [-] is the correlation between $\hat Q_{t}$ and $Q_{t}$, $\sigma_{\hat Q}$ and $\sigma_{Q}$ [\ms] are their standard deviations over the year, and $\overline{\hat Q}$ [\ms] is the annual mean of the discharge under test. The third term in Equation~\eqref{eq:kge} is the annual bias,
\begin{equation}
\mathrm{bias} = \frac{\overline{\hat Q}-\overline{Q}}{\overline{Q}}.
\label{eq:bias}
\end{equation}
We focus on the cells with high discharge, which are those whose annual-mean reference discharge exceeds 100~\ms. The threshold leaves out the headwater
cells, whose discharge is too small for a relative difference to carry meaning.
Unless stated otherwise, the spatial summaries are taken over these
high-discharge cells. They are the median of NSE, the median and 5th percentile of KGE, and the largest $|\mathrm{bias}|$.

We further consider three additional measures to quantify the difference in magnitude and timing. The first is the root-mean-square difference relative to the annual mean,
\begin{equation}
\mathrm{rRMSE} = \frac{1}{\overline{Q}}\sqrt{\frac{1}{T} \sum_{t}\left(\hat Q_{t}-Q_{t}\right)^2},
\label{eq:rrmse}
\end{equation}
where $T$ is the number of days in the year. The second is the relative error in the annual peak,
\begin{equation}
\Delta Q_{\mathrm{peak}}^{\mathrm{r}} = \frac{\max_t \hat Q_{t}-\max_t Q_{t}}{\max_t Q_{t}}.
\label{eq:peakerror}
\end{equation}
The third is the peak timing error, which is the day of the annual peak under test minus that of the reference,
\begin{equation}
\Delta t_{\mathrm{peak}} = \operatorname*{arg\,max}_t \hat Q_{t}-\operatorname*{arg\,max}_t Q_{t}.
\label{eq:peaktiming}
\end{equation}

Finally, we check the water balance at the global scale. Applying Equation~\eqref{eq:bias} to the total discharge of the outlet cells $o\in\mathcal{O}$, which are the cells that drain to the sea or to an inland sink, gives the global volume bias,
\begin{equation}
\mathrm{bias}_{\mathrm{vol}} = \frac{\sum_{o\in\mathcal{O}}\overline{\hat Q}_o-\sum_{o\in\mathcal{O}}\overline{Q}_o}{\sum_{o\in\mathcal{O}}\overline{Q}_o}.
\label{eq:volbias}
\end{equation}
This is the percentage bias that hydrologists use to check a water balance. Here it compares SURGE with the serial solution and shows how far stopping the iteration departs from that balance. To test the choice of the high discharge threshold, we also compute the KGE and bias summaries over the cells whose annual-mean discharge exceeds 10 and 1~\ms.

\section*{4\hspace{1em}Results}
\secanchor{4}{sec:results}

\subsection*{4.1\hspace{0.5em}SURGE matches the serial solution closely}
\secanchor{4.1}{sec:globalrunoff}

\begin{figure}[p]
    \centering
    \includegraphics[width=\linewidth]{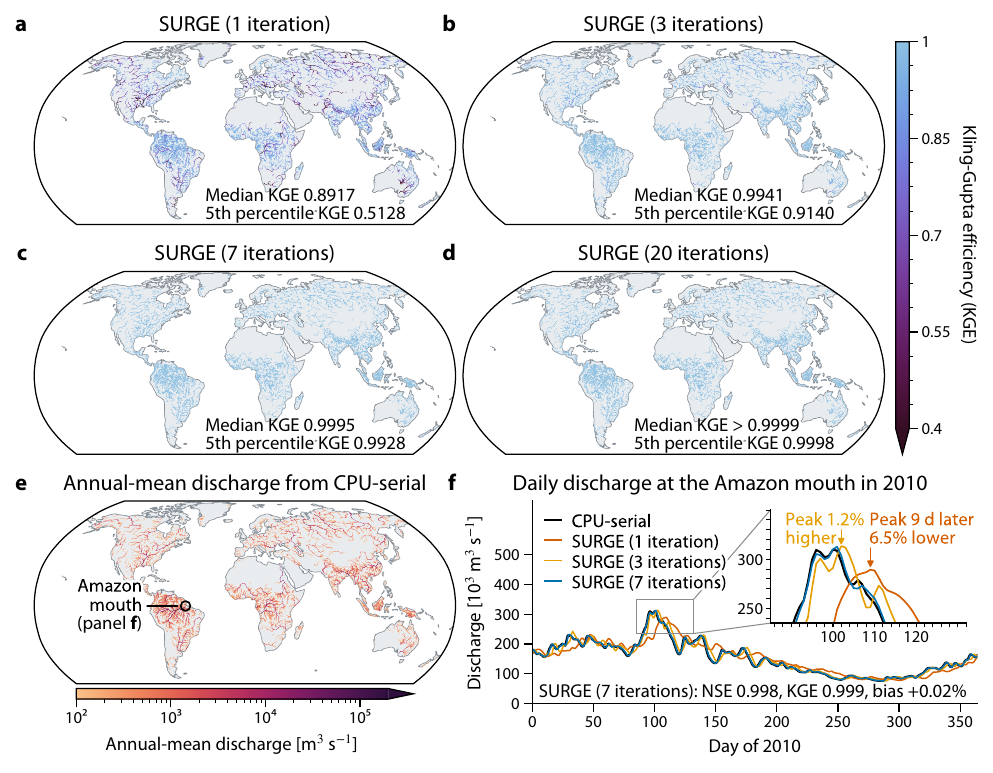}
    \caption{\textbf{SURGE converges to the serial solution across the global river network.} All panels use the 5 arc-minute river network driven by 2010 daily runoff, and the maps show high-discharge (annual-mean discharge exceeds 100~\ms) cells only. \textbf{(a--d)} Kling-Gupta efficiency (KGE) of SURGE against the CPU-serial solution after 1, 3, 7 and 20 iterations. \textbf{(e)} Annual-mean discharge of the CPU-serial solution. The circle marks the Amazon mouth, the cell of largest discharge in the global river network. \textbf{(f)}~Daily discharge at that cell through 2010. After seven iterations SURGE is indistinguishable from CPU-serial (see metrics in Section~\ref{sec:metrics}). The inset magnifies the April peak.}
    \label{fig:kge}
\end{figure}

SURGE reproduces the serial solution on the 5 arc-minute river network with only
seven iterations, and the difference between the two shrinks as the number of
iterations grows. The comparison runs for one year on the 2010 daily runoff and
is taken against CPU-serial over the high-discharge cells of Section~\ref{sec:metrics}. Leaving out the cells below that threshold does not
flatter the match, because they agree with the serial solution more closely than the high-discharge cells do (Table~\ref{tab:thresholds}). A single iteration already gives a median KGE of 0.892. Three iterations raise it to 0.994, seven
to 0.9995, and twenty to $>0.9999$, with a 5th percentile of 0.9998
(Figure~\ref{fig:kge}a--d). Seven iterations therefore leave a median gap to the serial solution ($1-\mathrm{KGE}$) more than 200 times smaller than a single
iteration does.

Too few iterations delay and flatten the flood wave. At the Amazon mouth, the cell with the largest discharge in the global river network, one iteration gives an annual peak nine days later and 6.5\% smaller than the serial one. Three iterations bring the peak to within 1.2\%, and seven reproduce the whole hydrograph, with an $\mathrm{NSE}$ of 0.998 and a $\mathrm{KGE}$ of 0.999 (Figure~\ref{fig:kge}e,f).

The number of iterations that SURGE needs depends on the resolution of the river network, and a finer grid needs more. We route each of the five river networks, at 30, 15, 5, 3 and 1 arc-minutes, for one year with the same 2010 daily runoff and compare each with its own CPU-serial solution at the high-discharge cells. We call the solution converged when 95\% of those cells reach
$\mathrm{KGE} \geq 0.99$. The 30 arc-minute river network serves as the benchmark and converges with two iterations ($k=2$). The 15 arc-minute river network needs 1.5 times as many ($k=3$), the 5 arc-minute river network 3.5 times as many ($k=7$), the 3 arc-minute river network 5.5 times as many ($k=11$), and the 1 arc-minute river network 15 times as many ($k=30$) (Figure~\ref{fig:iterations} and Table~\ref{tab:accuracy}).

Resolution acts through the Courant number. All five river networks use the same routing time step, so a finer grid has shorter reaches, and a flood wave crosses more cells in one time step. According to Equation~\eqref{eq:gain}, each iteration then leaves a larger fraction of the difference behind. From the 30 to the 1 arc-minute river network, the median Courant number over the compared cells rises 30-fold, from 0.15 to 4.53 (Table~\ref{tab:accuracy}), and the fraction $g_c$ left by an iteration, which Equation~\eqref{eq:gain} gives from these medians, rises from 0.13 to 0.82. Equation~\eqref{eq:iterations} shows that the iterations needed to reach a fixed tolerance scale as $1/\left|\ln g_c\right|$. This predicts about a tenfold increase between the two resolutions, the same order as the 15-fold increase that we observe. In other words, the theory explains why the finer grid needs more iterations, and the numbers agree with it.

When each river network runs with the iterations that it needs, all five match the serial solution equally closely. The median $\mathrm{NSE}$ is above 0.9999, the median $\mathrm{KGE}$ is above 0.9994, and the annual mean discharge stays within 0.9\% of the serial solution at every compared cell (Table~\ref{tab:accuracy}). The annual peaks match as well. At 95\% of the high-discharge cells, the peak of SURGE differs from the serial peak by at most 3.7\%, and at 98\% or more of them the peak falls on the same day or one day apart (Table~\ref{tab:morescores}).

The remaining difference comes from stopping the iteration and not from the arithmetic. On the 5 arc-minute river network, running SURGE in double precision, or solving level by level with the same four Newton steps, changes the discharge by less than $2\times10^{-6}$ of the annual mean at 95\% of the high-discharge cells. Stopping at seven iterations changes it by 0.22 (Table~\ref{tab:sources}), which is about $10^{5}$ times more.

\subsection*{4.2\hspace{0.5em}SURGE is 137 to 505 times faster than serial routing}
\secanchor{4.2}{sec:speedup}

\begin{figure}[p]
    \centering
    \includegraphics[width=\linewidth]{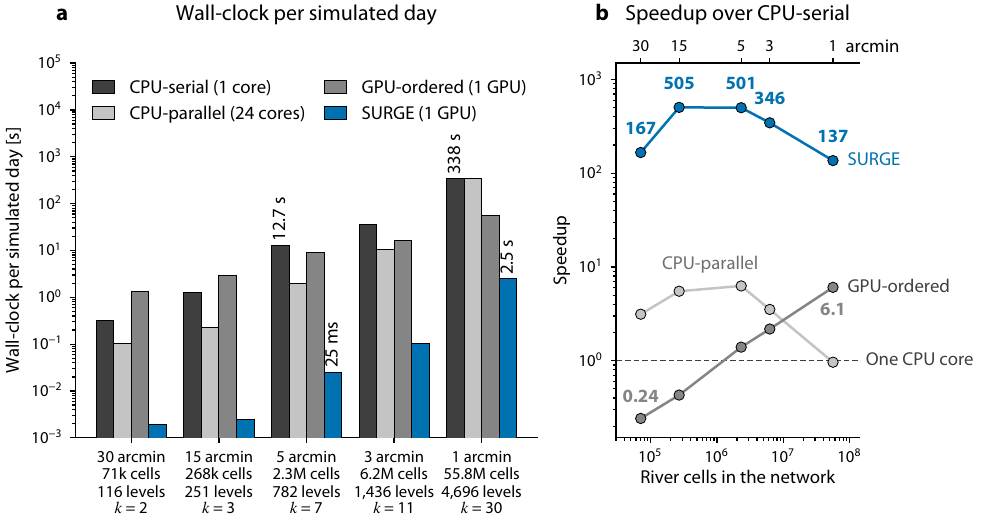}
    \caption{\textbf{Wall-clock and speedup of the four configurations at five resolutions.} GPU-ordered and SURGE run on one NVIDIA A100, and CPU-serial and CPU-parallel on an AMD EPYC 7713 with one and 24 cores, following the protocol of Table~\ref{tab:scaling}. Each river network is timed at the number of iterations $k$ it needs to match the serial solution. CPU-serial and GPU-ordered do not iterate, and CPU-parallel runs the same fixed point as SURGE on 24 cores at the same $k$. \textbf{(a)} Wall-clock per simulated day, which is 20 routing time steps of 4,320 s (Table~\ref{tab:app_parameters}). \textbf{(b)} The same runs as a speedup over CPU-serial against the number of river cells.} 
    \label{fig:throughput}
\end{figure}

Across the five resolutions of the global river network, from 30 to 1 arc-minutes, SURGE is 137 to 505 times faster than CPU-serial, with each river network run at the iterations it needs to match the serial solution (Figure~\ref{fig:throughput} and Table~\ref{tab:scaling}). The 5 arc-minute river network illustrates the gain. SURGE routes one simulated day in 25 milliseconds of wall-clock time against 12.7 seconds for CPU-serial, so a simulated year takes about 9.2 seconds where one CPU core needs about 77 minutes. The 1 arc-minute river network has 55.8 million river cells on 4{,}696 topological levels. SURGE routes a simulated day there in 2.5 seconds against 5.6 minutes (338 seconds), so a simulated year takes about 15 minutes where one CPU core needs about 34 hours.

The speedup is largest at the middle resolutions. It peaks at 505 times on the 15 arc-minute river network and holds at 501 times on the 5 arc-minute one. It is about three times smaller on the 30 arc-minute river network (167 times) and about four times smaller on the 1 arc-minute one (137 times), with 346 times at 3 arc-minutes in between (Figure~\ref{fig:throughput}b). Two factors that pull in opposite directions explain this, the number of river cells and the number of iterations per time step. The NVIDIA A100 GPU has 6{,}912 CUDA cores, and the global 30 arc-minute river network has 70{,}648 river cells. That is about ten cells for each CUDA core, too few to keep the card busy. A large part of the time then goes to submitting each parallel update to the card and waiting for its threads to be scheduled, and not to solving the cells. The global 1 arc-minute river network has 55.8 million river cells, about 8{,}000 for each CUDA core, enough to hide that overhead. Beyond 15 arc-minutes, however, the iterations keep rising, tenfold from three to thirty at 1 arc-minute (Figure~\ref{fig:iterations}), faster than the extra cells bring the overhead down. The cost of a simulated day is proportional to the number of iterations, and each extra iteration adds about 82 milliseconds to a simulated day on the 1 arc-minute river network, with no measurable cost outside the iterations (Table~\ref{tab:timestep}).

Two further configurations separate the roles of the reformulation and the card. GPU-ordered uses the same card without the reformulation, and CPU-parallel uses the reformulation without the card. Both stay far below SURGE. GPU-ordered updates all cells of one level together, but it must finish each of the 116 to 4{,}696 topological levels before it starts the next. It reaches only 0.24 to 6.1 times the speed of CPU-serial, and it is 23 to 1{,}177 times slower than SURGE on the same card (Figure~\ref{fig:throughput}b and Table~\ref{tab:scaling}). The same parallel iteration on 24 CPU cores reaches 3.1 to 6.3 times the speed of one core from 30 to 3 arc-minutes, and 0.96 times at 1 arc-minute, where the thirty iterations that it must also take cost more than the threads save (Table~\ref{tab:scaling}). The speedup therefore needs both parts, the reformulation that frees every cell from waiting for the cells upstream and a GPU wide enough to update all of them at once. Either part alone gains at most about six times the speed of one CPU core.

\begin{figure}[p]
    \centering
    \includegraphics[width=\linewidth]{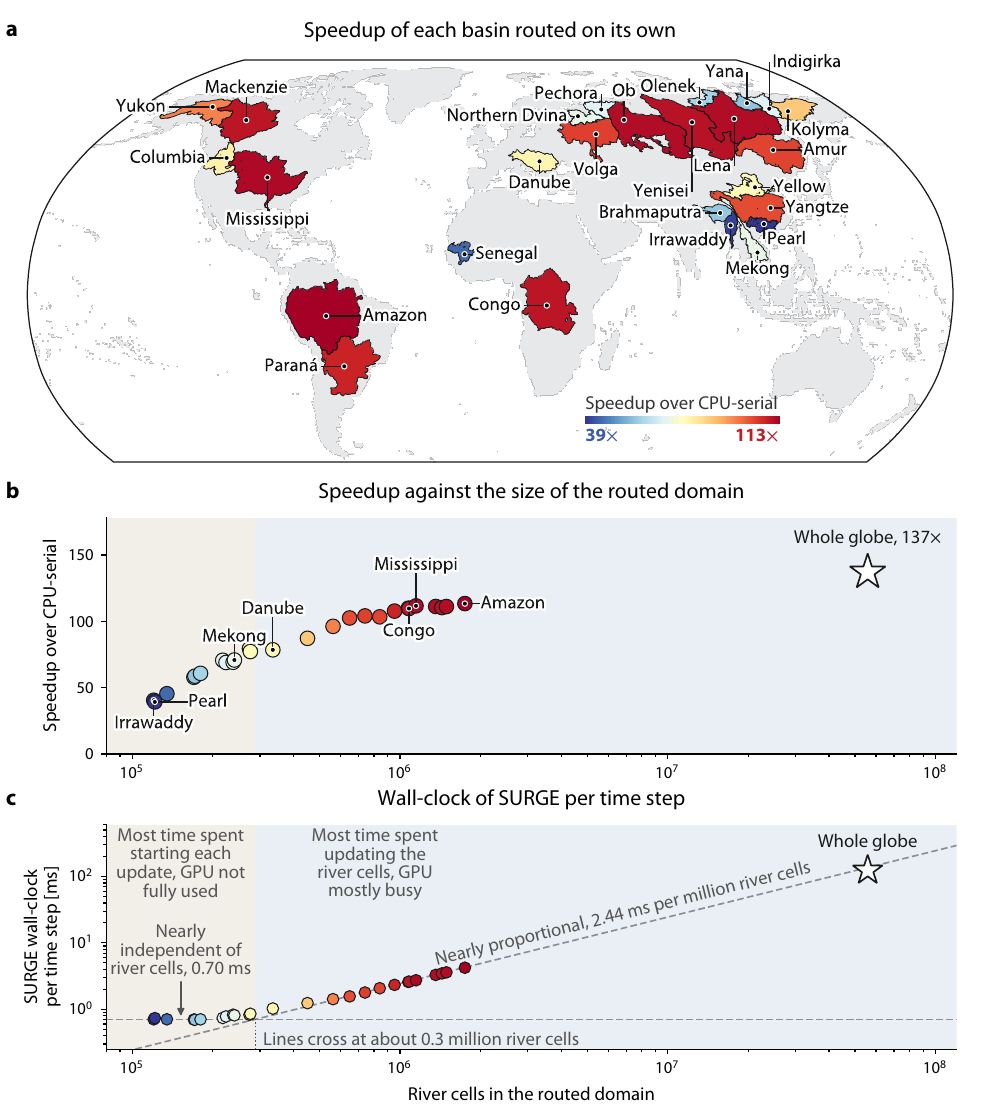}
    \caption{\textbf{Speedup and wall-clock of SURGE for 26 large river basins routed on their own.} The 1 arc-minute global river network is cut to the 26 large river basins of \citet{nijssen2001} and each basin is routed on its own, SURGE on one A100 against CPU-serial, the pairing of Table~\ref{tab:scaling}. \textbf{(a)} The basins colored by measured speedup, each labeled with its name. \textbf{(b)} The same speedups against the number of river cells in the routed domain, with the whole 1 arc-minute river network as the star. SURGE runs at thirty iterations throughout, the count that river network needs. \textbf{(c)} The wall-clock of SURGE per routing time step against the same numbers of river cells. The horizontal line is the median of the six basins below 0.2 million river cells, the sloping line is a least-squares fit through the origin to the twenty basins at or above 0.2 million river cells, and the two lines cross at about 0.3 million river cells.}
    \label{fig:basins}
\end{figure}

Refining the grid changes both the number of cells and the number of iterations. To separate the two, we route each of the 26 large river basins of \citet{nijssen2001} on its own. Each basin is cut from the 1 arc-minute river network and run with the same thirty iterations, so the number of cells is the only quantity that varies. The basins have between 120 thousand and 1.75 million river cells, which is 0.2 to 3\% of the global river network. The Amazon, the largest basin, reaches 113 times the speed of CPU-serial. This is about three times the speedup of the two smallest basins, 39 and 40 times, and about four fifths of the 137 times of the whole river network (Figure~\ref{fig:basins}). Most of the rise happens below about 0.3 million cells, where a basin gives the card too little work to cover the cost of starting each update (Figure~\ref{fig:basins}b,c). Above about 0.3 million cells the cost of starting each update is spread over ever more cells, so the wall-clock grows nearly in step with the number of cells and the speedup keeps rising, though more slowly.

The routing time step changes the iterations that SURGE needs but hardly its cost. We take the 4{,}320~s step as the benchmark. At 8{,}640~s, which is twice as long, the 5 arc-minute river network needs 1.7 times as many iterations (12) and the 1 arc-minute one 1.9 times as many (58). At 21{,}600~s, which is five times as long, they need 4.0 times (28) and 4.7 times (140) as many. The iterations therefore grow roughly in proportion to the time step, as the Courant number suggests. A simulated day still takes 3 to 20\% less time, because a day has fewer time steps (Table~\ref{tab:timestep}).

\subsection*{4.3\hspace{0.5em}Reservoir operation adds little to the cost of SURGE}
\secanchor{4.3}{sec:reservoirresults}
Rivers are not free-flowing everywhere. Dams and reservoirs regulate a large share of global streamflow, so a routing model built for global use has to operate them. At a reservoir cell, the storage-based release of Section~\ref{sec:reservoirs} replaces the kinematic wave, and the outflow becomes a decision bounded by the water available rather than a solution of Equation~\eqref{eq:cellscalar}. We now ask what that substitution costs SURGE, in wall-clock time and in iterations.

\begin{figure}[p]
    \centering
    \includegraphics[width=\linewidth]{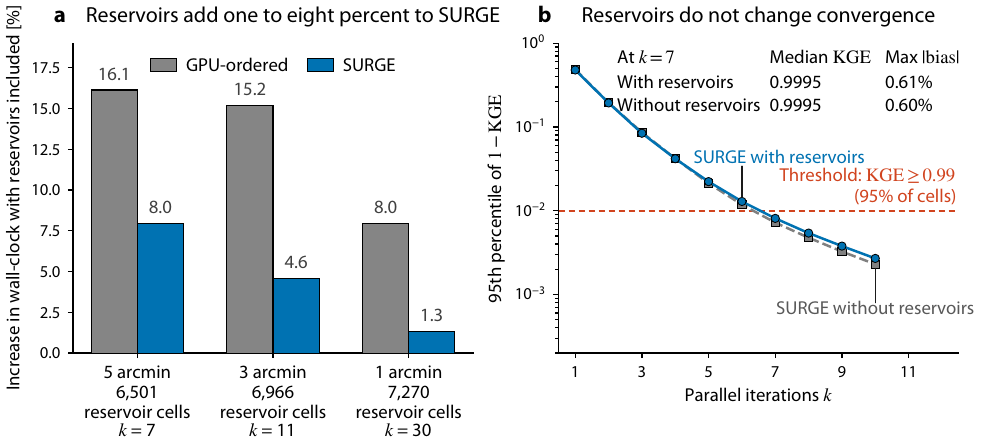}
    \caption{\textbf{Operating the reservoirs costs little and changes nothing about convergence.} The reservoirs of Section~\ref{sec:data}, where active, use the storage-based release of Section~\ref{sec:reservoirs} at each reservoir cell, and the timing runs of \textbf{(a)} use one NVIDIA A100. \textbf{(a)} Cost added by the reservoirs as a percentage of the wall-clock per simulated day without them, at 5, 3 and 1 arc-minutes, each river network timed at the iterations it needs to match the serial solution. \textbf{(b)} The criterion of Section~\ref{sec:globalrunoff} with and without the reservoirs, on the 5 arc-minute river network driven by the 2010 daily runoff. The curve is the 95th percentile of $1-\mathrm{KGE}$, so a point below the dashed line means that 95\% of cells reach $\mathrm{KGE}\geq0.99$. The run with the reservoirs is compared with GPU-ordered, which keeps the upstream-to-downstream order, and the run without them with CPU-serial. Seven iterations carry both past the threshold, so the reservoirs cost no extra iterations.}    
    \label{fig:reservoir}
\end{figure}

We find that the full dam set adds 1.3 to 8.0\% to the wall-clock time of SURGE, and the share falls as the grid is refined. We place the 7{,}320 dams on the global river networks and activate the release at each reservoir cell. Each river network runs at the iterations it needs to match the serial solution (Table~\ref{tab:accuracy}). Dams that fall in the same cell are merged, so a coarser grid puts more dams in one cell and gives fewer reservoir cells. On the 5 arc-minute river network, which has 6{,}501 reservoir cells, SURGE takes 27.3 milliseconds per simulated day with the dams active and 25.3 milliseconds without them (Table~\ref{tab:scaling}), an addition of 8.0\%. The addition falls to 4.6\% on the 3 arc-minute river network, which has 6{,}966 reservoir cells, and to 1.3\% on the 1 arc-minute river network, which has 7{,}270 reservoir cells (Figure~\ref{fig:reservoir}a). The dams therefore cost about six times less on the finest grid than on the 5 arc-minute one. GPU-ordered takes one pass per level and does not iterate. The dams add 8.0 to 16.1\% to its wall-clock time, about two to six times what they add to SURGE, and with the dams active it remains 24 to 386 times slower than SURGE.

Operating the reservoirs does not slow the convergence. On the 5 arc-minute river network routed for 2010 with the dams active, seven iterations match the serial solution, the same number as without them, and at every iteration count SURGE with the dams stays almost as close to the serial solution as SURGE without them (Figure~\ref{fig:reservoir}b). With the dams active, the reference is GPU-ordered, because CPU-serial carries no reservoirs. This agrees with the bounded gain of a reservoir cell (Equation~\eqref{eq:reslipschitz}). At seven iterations, the median KGE is 0.9995 and the largest annual bias is 0.61\%. SURGE therefore operates the reservoirs for up to about 8\% more computation and no extra iterations.

\section*{5\hspace{1em}Discussion}
\secanchor{5}{sec:discussion}

Assessing hydroclimate extremes, such as floods and droughts, and the terrestrial water cycle with robust uncertainty quantification requires large ensembles of high-resolution streamflow simulations, and river routing is what limits how many such simulations can be run. The land surface model computes runoff cell by cell, with no cell waiting on another, so the runoff simulation can be easily parallelized. River routing is harder to parallelize. In the implicit kinematic wave, each cell needs the newly updated flow of its upstream neighbors, so the river network has to be solved sequentially from the headwaters to the outlet. Earlier parallel schemes for the implicit kinematic wave either preserve this upstream-to-downstream ordering \citep{wang2011parallel, liu2014layered} or decompose the river network into independent basins \citep{david2015parallel, mizukami2021}, and both limit the speedup that can be reached.

Behind these limits sits a trade-off. Solving the cells together requires iteration, and iteration adds arithmetic. On a CPU, the added arithmetic costs more than the parallelism saves, so routing models stop at the serial scheme or keep its ordering. Our proposed SURGE model accepts the extra arithmetic and puts parallel hardware to work on it. Every iteration updates all cells at once, so the wall-clock time falls even though the total computation rises. The 1 arc-minute river network shows the exchange most clearly. SURGE performs thirty times as many cell updates as the serial scheme and is still 137 times faster (Figure~\ref{fig:throughput} and Table~\ref{tab:scaling}). The same iteration on 24 CPU cores gains nothing at that resolution, at 0.96 times the speed of one core. What makes the exchange worthwhile is the parallel capacity of a modern GPU, which puts thousands of cores on a single card. Only at that scale does it pay to solve the implicit kinematic wave by iterating over the whole river network instead of walking down it, which is why the approach becomes practical now rather than decades ago.

\begin{figure}[p]
    \centering
    \includegraphics[width=\linewidth]{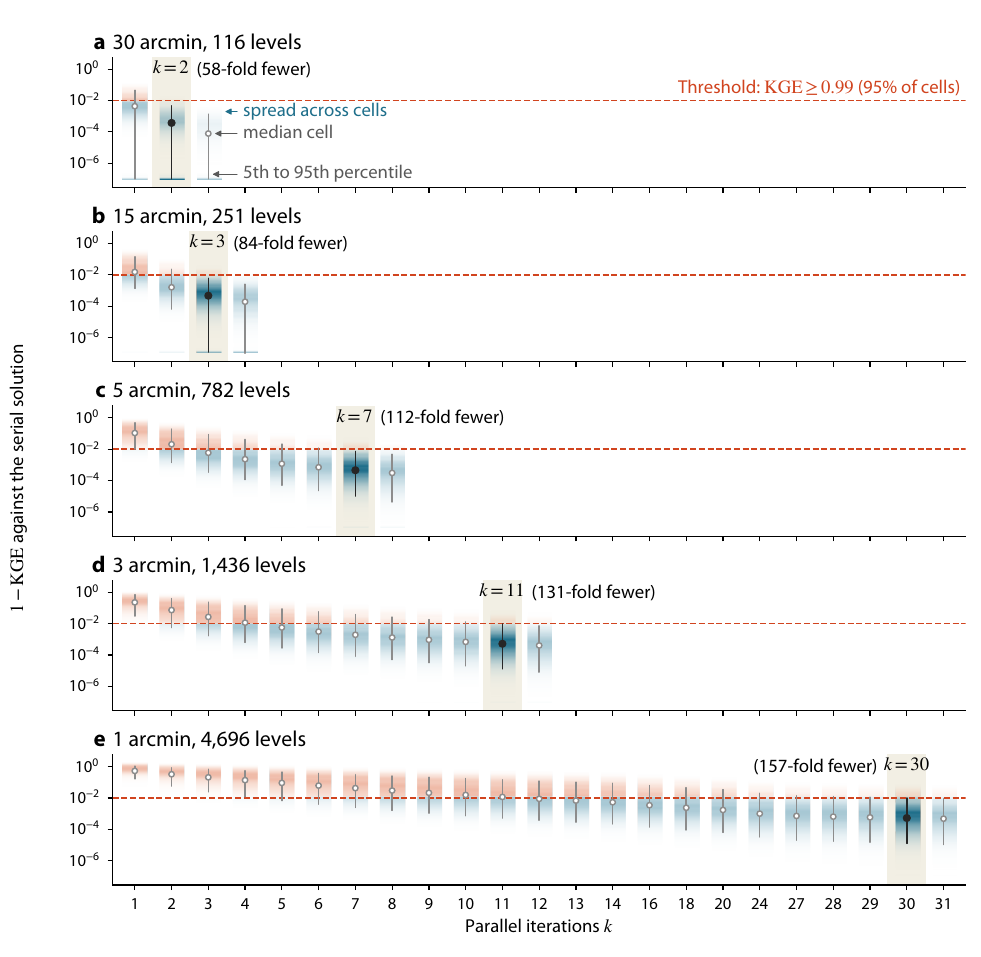}
    \caption{\textbf{Iterations needed to match the serial solution.} One row per global river network, from 30 arc-minutes to 1 arc-minute, each driven by the 2010 daily runoff of Section \ref{sec:data} and compared with its own CPU-serial solution over its high-discharge cells. The level count in each title is the number of sequential steps that the partially parallel scheme of Figure \ref{fig:method}c must work through in order on the same river network. Each column shows the distribution of $1-\mathrm{KGE}$ across those cells after $k$ parallel iterations, shaded by how many cells fall there (red above the threshold and blue below it) with the median as a circle and the 5th to 95th percentile as a line. The dashed line is the threshold, $\mathrm{KGE}\geq0.99$ at 95\% of the cells, and the shaded column is the first $k$ that meets it, drawn in black. Each row stops one iteration past that $k$. Values below $10^{-7}$ are drawn at $10^{-7}$, the resolution of the single-precision comparison.}
    \label{fig:iterations}
\end{figure}

We demonstrate the validity of this exchange with both theory and  numerical experiments. The kinematic wave is a first-order hyperbolic equation, so a change in the flow travels downstream at a finite speed and never travels upstream. Two results follow from that property. SURGE equals the serial solution after as many iterations as the river network has topological levels, because each iteration carries exact information one level further down, and the leftover error falls by the factor $g_c = \Cr/(1+\Cr)$ in every iteration (Equation~\eqref{eq:gain}). The numerical experiments on five resolutions agree with both. Between 2 and 30 parallel iterations reproduce the serial solution, 2 on the 30 arc-minute river network and 30 on the 1 arc-minute one (Figure~\ref{fig:iterations} and Table~\ref{tab:accuracy}). Because the partially parallel scheme needs one pass per topological level, SURGE shortens the chain of sequential steps from 116 levels to 2 iterations on the 30 arc-minute river network, a 58-fold reduction, and from 4{,}696 levels to 30 iterations on the 1 arc-minute one, a 157-fold reduction. The iterations needed rise with the Courant number, which the finer grids raise, as the theory predicts (Equation~\eqref{eq:iterations}).

The speed of SURGE makes parameter calibration and uncertainty analysis affordable over large river networks, both of which need many model runs. On the global 5 arc-minute river network, one simulated year of routing takes about 9.2 seconds on one GPU against about 77 minutes for CPU-serial, which is 501 times faster (Table~\ref{tab:scaling}). A thousand-run calibration of routing parameters therefore shrinks from almost two months of serial routing to under three hours. On the global 1 arc-minute river network, one simulated year takes about 15 minutes. Computational cost usually limits a parameter-uncertainty ensemble to a few tens of members \citep{beven1992glue}, and a hundred-member ensemble now runs in about a day on one card. These ensembles run their members one after another, and the reformulation opens a second way to use the card. Every step of the parallel iteration is a tensor operation over the whole river network, so an ensemble dimension can extend every array, and the members can be routed together in one pass. This fills a card that a single small river network leaves idle.

The difference between SURGE and the serial solution is far smaller than the difference between a global hydrological model and gauged discharge. At the iteration counts that each river network needs, the median $\mathrm{NSE}$ is above 0.9999 and the median $\mathrm{KGE}$ is above 0.9994 over the high-discharge cells (Figure~\ref{fig:iterations} and Table~\ref{tab:accuracy}). A global hydrological model, by comparison, reaches a $\mathrm{KGE}$ of 0.6 at fewer than a third of gauges \citep{lin2019grades}. The iteration error is therefore much smaller than the error that already separates a simulated hydrograph from observed discharge, which comes from the runoff forcing and the channel geometry. Stopping the iteration early also leaves a small imbalance in the water budget, because a cell takes its inflow from the previous iteration while the cell above it has already moved on. Over the whole year simulation, the global volume bias of SURGE is $+$0.02 to $+$0.04\% (Table~\ref{tab:morescores}). An application that needs a smaller difference can run more iterations, at a cost that rises in proportion (Section~\ref{sec:speedup}). One that accepts a larger difference can run fewer and save in the same proportion.

SURGE uses iteration to relax only the order in which the cells are executed, and it keeps the coupling between them. GPU-ordered shows what the alternative costs. It keeps the order, it must finish every level before the next can start, and it runs 23 to 1{,}177 times slower than SURGE on the same card (Figure~\ref{fig:throughput}b and Table~\ref{tab:scaling}). The shared-memory CPU schemes built on the same ordering \citep{wang2011parallel, liu2014layered} have the same limit. Methods that split the river network into parts recover parallelism only by leaving a serial mainstem or by cutting the coupling to the upstream cells \citep{david2015parallel, mizukami2021}. Splitting also stops improving beyond about sixty processors, and \citet{mizukami2021} name a single large basin as the case that remains to be solved. That is the case measured here, where each of the 26 large basins routed on its own runs 39 to 113 times faster than one CPU core (Figure~\ref{fig:basins}). 

A different route avoids the ordering altogether, by giving up the implicit scheme. Explicit models are parallel by construction, because every cell takes its upstream inflow from the previous time step, but they pay for it in the number of time steps. CaMa-Flood on a GPU advances a simulated day at 1 arc-minute in about 5{,}300 steps \citep{kang2026camafloodgpu}, whereas SURGE takes 20 time steps of 30 iterations each, which is 600 updates of every cell and about nine times fewer. \citet{hascoet2026diffrouting} reach full parallelism instead by restricting the routing to a linear time-invariant form, in which the wave speed does not change with discharge (Table~\ref{tab:routingfamilies}). SURGE keeps that dependence through iteration.

Several limitations should be noted. SURGE inherits the assumptions of the kinematic wave, which ignores the acceleration and pressure-gradient terms of the momentum equation. The assumption does not hold where the water surface is controlled from downstream, as in a backwater reach, behind a dam, or across a flat coastal delta. Information then travels upstream as well as downstream, so the finite-termination argument of Section~\ref{sec:courant} no longer applies. Such situations call for a different equation and a different parallelization, as in the models that solve the local-inertial equations with an explicit time step \citep{bates2010inertial, yamazaki2013inertial}. Extending SURGE to the local-inertial equations is a natural next step.

SURGE is a standalone routing solver, which is a design choice rather than a shortcoming. It needs only a runoff field and a flow-direction map, so it is not tied to any particular land-surface or hydrological model. The choice does mean that the speedups reported here are for the routing step alone, and that an end-to-end speedup for a complete hydrological simulation also depends on the cost of generating the runoff, which this study does not address. It also means that the experiments drive SURGE one way, by runoff alone. In most global hydrological models the routing exchanges water with the rest of the model through abstraction for water demand, evaporation from open water, lakes and reservoirs, and exchange with groundwater \citep{telteu2021}. Future work can represent those exchanges, because SURGE can replace the serial solver of such a model without changing them, as long as they are computed outside the routing solve and held fixed within each routing time step.

Finally, the iterations that a river network needs depend on its Courant number (Equation~\eqref{eq:gain} and Table~\ref{tab:accuracy}). The grid, the routing time step, and the channel geometry determine that number. The counts reported here come from the 30 to 1 arc-minute river networks at a time step of 4{,}320~s and, for two of them, at 8{,}640 and 21{,}600~s (Table~\ref{tab:timestep}), so they are a guide and not a fixed value for a model built differently. All river networks also use one Manning roughness and one bed slope of $10^{-3}$ (Table~\ref{tab:app_parameters}), whereas the beds of large lowland rivers slope by only about $10^{-5}$ to $10^{-4}$. The wave speed varies with $S_0^{0.3}$ (Equation~\eqref{eq:kinematic}), so on such mainstems, where the largest differences collect (Section~\ref{sec:courant}), the Courant number would be up to four times smaller and fewer iterations would be needed.

\section*{6\hspace{1em}Conclusions}
\secanchor{6}{sec:conclusions}

In this study, we develop \textbf{SURGE} (\underline{\textbf{S}}calable \underline{\textbf{U}}pstream-decoupled \underline{\textbf{R}}outing on \underline{\textbf{G}}PU \underline{\textbf{E}}ngine), a GPU-based river routing model that moves water through every cell of the river network in parallel rather than working down the river network sequentially. The conventional implicit kinematic wave has to follow that order, because a cell cannot be solved until the cells above it are, which is why routing has stayed on a single processor while the rest of the hydrological model moved onto parallel hardware. SURGE removes the restriction through iteration. Every cell takes the discharge of its upstream neighbors from the previous iteration, so no cell waits for another within a time step and the river network decouples into independent cell updates. The information that each cell receives lags by one cell, but the error that lag leaves shrinks with every iteration, and a few iterations come close to the solution that solving the cells in order gives. Although these extra iterations add computation, the parallel capacity of the GPU turns that computation into a shorter wall-clock time. We verify the approach against the cell-by-cell solution on the complete global river network at spatial resolutions from 30 to 1 arc-minutes, with both theory and numerical experiments.

SURGE matches the cell-by-cell solution at every resolution that we test, and a finer grid needs more iterations, because a flood wave then crosses more cells in one time step. Two iterations are enough on the 30 arc-minute river network, and the 1 arc-minute river network needs 30 iterations. SURGE routes the 56-million-cell 1 arc-minute global river network 137 times faster than serial routing on one CPU core, and the 15 arc-minute river network 505 times faster. The gain grows with the size of the routed domain, so routing each of the 26 large river basins on its own reaches at most 113 times one CPU core against 137 times for the globe as a whole. Global coverage is therefore the regime in which SURGE pays off most. This reverses the usual practice of cutting the world into regions so that each piece fits the available hardware \citep{mizukami2021, liu2023parallel}. Operating the full reservoir set, which represents the largest human alteration of streamflow, adds up to about 8\% to the wall-clock time and needs no extra iterations.

Our proposed SURGE model requires only a runoff field and a flow-direction map, so it is not tied to any particular land-surface or hydrological model. Thousand-member uncertainty ensembles, calibration loops that include routing, and global simulation at the finest resolutions in current use all become affordable on a single GPU. The 1 arc-minute river network routed here approaches the kilometer-scale target set out by \citet{wood2011hyper}, and because the advantage of SURGE grows rather than fades as the domain grows at a given resolution, hyper-resolution routing of the global river network is now a question of data and memory rather than of solver speed. The same property enables SURGE to serve as the routing component of a coupled land-surface or Earth system model, which has to cover the globe in any case, and to keep pace with it as the resolution rises.

\clearpage
\section*{Open Research}
\textbf{SURGE} (\underline{\textbf{S}}calable \underline{\textbf{U}}pstream-decoupled \underline{\textbf{R}}outing on \underline{\textbf{G}}PU \underline{\textbf{E}}ngine) is available from the \underline{\textbf{P}}athways for \underline{\textbf{RE}}silient \underline{\textbf{P}}lanning of water-energy-food \underline{\textbf{Nex}}us \underline{\textbf{T}}ransformation (PREP-NexT) Lab's GitHub repository at \url{https://github.com/PREP-NexT/SURGE}. GPU results were produced with PyTorch~2.6 and CUDA~11.8 on an NVIDIA A100 (40~GB) using the TorchInductor backend under Python~3.11. The reported speedups were also reproduced under PyTorch~2.5.

All input data are publicly available. The 3 and 1 arc-minute flow-direction maps are the CaMa-Flood global river maps at \url{http://hydro.iis.u-tokyo.ac.jp/~yamadai/cama-flood/}, built on MERIT Hydro \citep{yamazaki2019merit}. The 5 arc-minute flow-direction map is from CWatM at \url{https://cwatm.iiasa.ac.at} \citep{burek2020cwatm}, and the corresponding daily runoff data are hosted at \url{https://data.isimip.org}. The 30 and 15 arc-minute flow-direction maps are upscaled from it with pyflwdir \citep{eilander2021}, available at \url{https://github.com/Deltares/pyflwdir}. The GRanD~v1.3 dam dataset \citep{lehner2011grand} is available at \url{https://www.globaldamwatch.org/grand} and is georeferenced using GeoDAR \citep{wang2022geodar}, hosted at \url{https://doi.org/10.5281/zenodo.6163413}.

\section*{Acknowledgments}
X.H. acknowledges support from the Global Climate Research Prize. H.K. was supported by the Ministry of Science and ICT through the National Research Foundation of Korea (RS-2025-02312954, RS-2021-NR055516). The computational work for this study was partially performed on the resources of the National Supercomputing Centre, Singapore. We thank NVIDIA for providing the cloud GPU credits and Naota Hanasaki for helpful discussions. 

\section*{Author contributions}
Z.L.: Conceptualization, methodology, software, formal analysis, investigation, validation, visualization, writing -- original draft. J.Q.: Writing -- review and editing. P.B.: Writing -- review and editing. M.P.: Writing -- review and editing. K.Y.: Writing -- review and editing. H.K.: Writing -- review and editing. X.H.: Conceptualization, supervision, resources, funding acquisition, writing -- review and editing.

\section*{Competing interests}
The authors declare no competing interests.

\newpage
\bibliography{refs}

\clearpage
\begin{table}[p]
\centering
\caption{\textbf{Routing formulations, solution schemes, and capabilities of current models.} Models are grouped by whether each is built into a hydrological model or stands alone, meaning it is driven by the runoff of a land surface model, and within each group they are ordered by the year the model was introduced. A tick marks a property the model has. The source code read for each model is listed in Table~\ref{tab:sourcesread}, and Supplementary Note~\ref{sn:2} gives the routing equations and solution methods behind the table.}
\label{tab:routingfamilies}
\footnotesize
\setlength{\aboverulesep}{0pt}\setlength{\belowrulesep}{0pt}\renewcommand{\arraystretch}{1.05}%
\setlength{\tabcolsep}{3pt}%
\rowcolors{2}{tabpale}{tabband}%
\begin{tabular}{>{\cellcolor{white}\centering\arraybackslash}m{0.63cm}>{\raggedright\arraybackslash}p{2.75cm}>{\raggedright\arraybackslash}p{2.85cm}>{\raggedright\arraybackslash}p{3.7cm}lcccc}
\toprule
\rowcolor{tabhead}\multicolumn{1}{>{\columncolor{tabhead}}c}{} & \hd{Model} & \hd{Reference} & \hd{Routing formulation} & \hd{Solution scheme} & \rothead{\hd{GPU support}} & \rothead{\hd{\shortstack[l]{Varying\\wave speed}}} & \rothead{\hd{\shortstack[l]{Allows large\\time steps}}} & \rothead{\hd{Reservoir operation}} \\
\midrule
 & H08 & \citealp{hanasaki2008h08} & Linear reservoir & Partially parallel &  &  & \checkmark & \checkmark \\
& LISFLOOD & \citealp{vanderknijff2010lisflood} & Kinematic wave (implicit) & Partially parallel &  & \checkmark & \checkmark & \checkmark \\
& SWAT+ & \citealp{arnold1998swat, bieger2017swatplus} & Muskingum or variable storage & Serial &  & \checkmark & \checkmark & \checkmark \\
& PCR-GLOBWB 2 & \citealp{sutanudjaja2018pcrglobwb} & Travel time & Serial &  &  & \checkmark & \checkmark \\
& CWatM & \citealp{burek2020cwatm} & Kinematic wave (implicit) & Serial &  & \checkmark & \checkmark & \checkmark \\
& WaterGAP2 & \citealp{mullerschmied2021} & Storage-based, Manning velocity & Serial &  & \checkmark & \checkmark & \checkmark \\
\multirow{-10}{*}{\rotatebox[origin=c]{90}{\shortstack{Part of a\\hydrological model}}} & wflow & \citealp{vanverseveld2024wflow} & Kinematic wave (implicit) & Partially parallel &  & \checkmark & \checkmark & \checkmark \\
\midrule
 & Lohmann routing & \citealp{lohmann1996} & Unit hydrograph & Fully parallel &  &  & \checkmark &  \\
& TRIP & \citealp{okisud1998trip, oki1999trip} & Linear reservoir & Partially parallel &  &  & \checkmark &  \\
& HRR & \citealp{beighley2009hrr} & Kinematic hillslope, Muskingum-Cunge channel & Partially parallel &  & \checkmark & \checkmark &  \\
& RAPID & \citealp{david2011rapid, tavakoly2023rapidres} & Muskingum & Fully parallel &  &  & \checkmark & \checkmark \\
& CaMa-Flood & \citealp{yamazaki2011camaflood, yamazaki2013inertial, kang2026camafloodgpu} & Local inertial (explicit) & Fully parallel & \checkmark & \checkmark &  & \checkmark \\
& HyMAP & \citealp{getirana2012hymap} & Kinematic, diffusive or local inertial (explicit) & Fully parallel &  & \checkmark &  & \checkmark \\
& MOSART & \citealp{li2013mosart} & Kinematic or diffusion wave (explicit) & Fully parallel &  & \checkmark &  & \checkmark \\
& Hillslope-link & \citealp{small2013tree} & Nonlinear reservoir per link & Partially parallel &  & \checkmark & \checkmark &  \\
& mizuRoute & \citealp{mizukami2016, mizukami2021} & Unit hydrograph or kinematic wave & Partially parallel &  & \checkmark & \checkmark & \checkmark \\
& mRM & \citealp{thober2019mrm} & Muskingum-Cunge & Serial &  &  & \checkmark &  \\
& National Water Model & \citealp{read2023nwm, ogden2026nextgen} & Muskingum-Cunge & Serial &  & \checkmark & \checkmark & \checkmark \\
& $\delta$MC & \citealp{bindas2024routing} & Muskingum-Cunge & Partially parallel &  & \checkmark & \checkmark &  \\
& Tiger-HLM & \citealp{binjolkar2026tigerhlm} & Nonlinear reservoir per link & Partially parallel &  & \checkmark & \checkmark &  \\
\multirow{-20}{*}{\rotatebox[origin=c]{90}{\shortstack{Standalone\\routing model}}} & Hascoet et al. & \citealp{hascoet2026diffrouting} & Linear time-invariant & Fully parallel & \checkmark &  & \checkmark &  \\
\cmidrule{2-9}
& \textbf{SURGE} & \textbf{this study} & \textbf{Kinematic wave (implicit)} & \textbf{Fully parallel} & \checkmark & \checkmark & \checkmark & \checkmark \\
\bottomrule
\end{tabular}
\par\vspace{3pt}
{\footnotesize\raggedright
\textit{Notes:} The three solution schemes are the three ways of solving one river network drawn in Figure~\ref{fig:method}: serial in panel \textbf{b}, partially parallel in panel \textbf{c}, and fully parallel in panel \textbf{d}.\par}
\end{table}

\clearpage
\begin{table}[p]
\centering\footnotesize
\caption{\textbf{Input data.} Forcings used by each experiment are detailed in Table~\ref{tab:experiments}.}
\label{tab:data}
\setlength{\aboverulesep}{0pt}\setlength{\belowrulesep}{0pt}\renewcommand{\arraystretch}{1.05}%
\rowcolors{2}{tabpale}{tabband}%
\begin{tabularx}{\linewidth}{p{0.17\linewidth}>{\raggedright\arraybackslash}p{0.20\linewidth}X}
\toprule
\rowcolor{tabhead}\hd{Data} & \hd{Specification} & \hd{Source} \\
\midrule
Flow direction & 30, 15 arcmin & Upscaled from the 5 arcmin map \citep{eilander2021} \\
Flow direction & 5 arcmin & CWatM static routing input from MERIT hydrography \citep{burek2020cwatm} \\
Flow direction & 3, 1 arcmin & CaMa-Flood global maps upscaled from MERIT Hydro \citep{yamazaki2009flow, yamazaki2019merit} \\
Runoff & 30 arcmin, daily, 2010 & Simulated by CWatM under the historical climate forcing of ISIMIP3a (GSWP3--W5E5) \citep{lange2019isimip3basd, cucchi2020wfde5, lange2021w5e5} \\
Runoff & Steady, 2\,mm\,day$^{-1}$ & Prescribed for the timing runs (Section~\ref{sec:experiments}) \\
Reservoirs & 7{,}320 dams, 6{,}881\,km$^3$ & GRanD~v1.3 \citep{lehner2011grand}, georeferenced through GeoDAR \citep{wang2022geodar} \\
Basin boundaries & 26 large river basins & \citet{nijssen2001} \\
\bottomrule
\end{tabularx}
\end{table}

\clearpage
\begin{table}[p]
\centering\footnotesize
\caption{\textbf{Channel geometry, discretization, and solver settings.}}
\label{tab:app_parameters}
\setlength{\aboverulesep}{0pt}\setlength{\belowrulesep}{0pt}\renewcommand{\arraystretch}{1.05}%
\rowcolors{2}{tabpale}{tabband}%
\begin{tabularx}{\linewidth}{p{0.08\linewidth}p{0.24\linewidth}Xp{0.13\linewidth}}
\toprule
\rowcolor{tabhead}\hd{Symbol} & \hd{Meaning} & \hd{Value or definition} & \hd{Unit} \\
\midrule
$n$ & Manning roughness & $0.03$ & s\,m$^{-1/3}$ \\
$S_0$ & Bed slope & $10^{-3}$ & --- \\
$U$ & Upstream drainage area & Total area of all cells draining to it & km$^2$ \\
$w$ & Channel width & $3\sqrt{U}$ & m \\
$P$ & Effective wetted perimeter & $w+2$ & m \\
$\beta$ & Exponent in Equation~\eqref{eq:kinematic} & $3/5=0.6$ & --- \\
$\alpha$ & Kinematic coefficient & $(nP^{2/3}/\sqrt{S_0})^\beta$, Equation~\eqref{eq:kinematic} & m$^{1/5}$\,s$^{3/5}$ \\
$\Delta x$ & Channel length & East--west cell spacing, $\times\sqrt{2}$ for diagonal cells at 30 to 5 arcmin, with a floor of 1{,}000 & m \\
$\Delta t$ & Routing time step & $4{,}320$, that is 20 time steps per day & s \\
$k$ & Parallel iterations & Set for each river network, from two at 30 arcmin to thirty at 1 arcmin (Table~\ref{tab:accuracy}), and swept where an experiment tests the choice of $k$ (Table~\ref{tab:experiments}) & --- \\
$m$ & Newton steps per iteration & $4$ & --- \\
$Q_{\min}$ & Minimum discharge & $10^{-6}$, a lower bound that keeps $Q$ positive & \ms \\
$q$ & Lateral inflow per length & Prescribed, and calculated as $R_{\mathrm{runoff}}A_{\mathrm{cell}}/(1000\Delta x)$ in the runoff-driven experiments (Section~\ref{sec:data}), with $R_{\mathrm{runoff}}$ [mm\,s$^{-1}$] the daily mean runoff, $A_{\mathrm{cell}}$ [m$^2$] the cell area, and 1000 converting millimeters to meters & m$^2$\,s$^{-1}$ \\
\bottomrule
\end{tabularx}
\end{table}

\clearpage
\begin{table}[p]
\centering\footnotesize
\caption{\textbf{Experiments.} Rows are grouped by the question they answer. Each experiment lists the configurations of Table~\ref{tab:schemes} that it compares, and a slash under $k$ marks a configuration that does not iterate.}
\label{tab:experiments}
\newlength{\expCfgW}\setlength{\expCfgW}{0.18\linewidth}%
\newlength{\expKW}\setlength{\expKW}{0.10\linewidth}%
\newlength{\expResW}\setlength{\expResW}{0.09\linewidth}%
{\renewcommand{\tabularxcolumn}[1]{m{#1}}%
\setlength{\aboverulesep}{0pt}\setlength{\belowrulesep}{0pt}%
\setlength{\tabcolsep}{4pt}%
\renewcommand{\arraystretch}{1.05}%
\newcommand{\cfgsep}{\arrayrulecolor{black!35}\specialrule{0.3pt}{1.5pt}{1.5pt}\arrayrulecolor{black}}%
\newcommand{\cfg}[1]{\multicolumn{3}{@{}c@{}}{\begin{tabular}[c]{>{\raggedright\arraybackslash}m{\expCfgW}>{\centering\arraybackslash}m{\expKW}>{\centering\arraybackslash}m{\expResW}}\noalign{\vspace{3pt}}#1\\\noalign{\vspace{3pt}}\end{tabular}}}%
\begin{tabularx}{\linewidth}{>{\raggedright\arraybackslash}m{0.20\linewidth}>{\raggedright\arraybackslash}m{0.09\linewidth}>{\raggedright\arraybackslash}X>{\raggedright\arraybackslash}m{\expCfgW}>{\centering\arraybackslash}m{\expKW}>{\centering\arraybackslash}m{\expResW}}
\toprule
\rowcolor{tabhead}\textbf{Experiment} & \textbf{River network} & \textbf{Forcing and length} & \textbf{Configurations} & $\boldsymbol{k}$ & \textbf{Reservoirs} \\
\midrule
\qband{\textit{How closely does SURGE match the serial solution?}}
\midrule
Difference from the serial solution against the number of iterations & 30, 15, 5, 3, 1 arcmin & 2010 daily runoff, one year after a one-year spin-up$^{*}$ & \cfg{SURGE & 1--20 (1--32 at 1 arcmin) & no \\ \cfgsep CPU-serial & / & no} \\
\cmidrule{1-6}
Sources of the difference from the serial solution & 5 arcmin & 2010 daily runoff, one year from the same start$^{*}$ & \cfg{SURGE & 7 & no \\ \cfgsep SURGE in double precision & 7 & no \\ \cfgsep GPU-ordered in double precision & / & no \\ \cfgsep CPU-serial & / & no} \\
\midrule
\qband{\textit{How much faster than serial routing is SURGE while it matches the serial solution closely?}}
\midrule
Speedup over the serial reference at five resolutions & 30, 15, 5, 3, 1 arcmin & Steady runoff of 2\,mm\,day$^{-1}$, mean over 600 time steps\textsuperscript{\#} & \cfg{SURGE & 2, 3, 7, 11, 30 & no \\ \cfgsep CPU-serial & / & no \\ \cfgsep CPU-parallel & 2, 3, 7, 11, 30 & no \\ \cfgsep GPU-ordered & / & no} \\
\cmidrule{1-6}
Speedup against the size of the routed domain, 26 large basins each routed on its own & 1 arcmin & Steady runoff of 2\,mm\,day$^{-1}$, mean over 600 time steps\textsuperscript{\#} & \cfg{SURGE & 30 & no \\ \cfgsep CPU-serial & / & no} \\
\cmidrule{1-6}
Iterations and wall-clock at routing time steps of 4{,}320, 8{,}640 and 21{,}600\,s & 5, 1 arcmin & 2010 daily runoff, one year (match), and steady runoff of 2\,mm\,day$^{-1}$, mean over 600 time steps\textsuperscript{\#} (wall-clock) & \cfg{SURGE, 5 arcmin & 7, 12, 28 & no \\ \cfgsep SURGE, 1 arcmin & 30, 58, 140 & no \\ \cfgsep CPU-serial, 5 arcmin & / & no \\ \cfgsep GPU-ordered in double precision, 1 arcmin & / & no} \\
\midrule
\qband{\textit{How does reservoir operation affect the speed of SURGE and its match to the serial solution?}}
\midrule
Cost of operating the reservoirs & 5, 3, 1 arcmin & Steady runoff of 2\,mm\,day$^{-1}$, mean over 600 time steps\textsuperscript{\#} & \cfg{SURGE & 7, 11, 30 & yes and no \\ \cfgsep GPU-ordered & / & yes and no} \\
\cmidrule{1-6}
Difference from the serial solution against the number of iterations, with the reservoirs operated & 5 arcmin & 2010 daily runoff, one year & \cfg{SURGE & 1--10 & yes and no \\ \cfgsep GPU-ordered & / & yes \\ \cfgsep CPU-serial & / & no} \\
\bottomrule
\end{tabularx}}
\par\vspace{3pt}
{\footnotesize\raggedright
\textit{Notes:}\par
$^{*}$\,Both solutions start from the same field, spun up by a one-year integration with eight iterations, so the difference comes from the number of iterations alone.\par
\textsuperscript{\#}\,The cost per time step of SURGE and GPU-ordered does not depend on the runoff, but CPU-serial stops its Newton solve on a tolerance and so depends on the flow. Every configuration is therefore timed from the same steady state. The mean over 600 time steps after 10 warm-up steps, one month at 4{,}320\,s, averages out the variation between steps.\par}
\end{table}

\clearpage
\begin{table}[p]
\centering\footnotesize
\caption{\textbf{Compute configurations compared in this study.} Note: CPU-serial is written in C++, which favors the serial reference and makes the reported speedups conservative.}
\label{tab:schemes}
\setlength{\aboverulesep}{0pt}\setlength{\belowrulesep}{0pt}\renewcommand{\arraystretch}{1.05}%
\rowcolors{2}{tabpale}{tabband}%
\begin{tabularx}{\linewidth}{llllX}
\toprule
\rowcolor{tabhead}\hd{Name} & \hd{Solution scheme} & \hd{Schematic} & \hd{Implementation} & \hd{Hardware} \\
\midrule
CPU-serial & Serial & Figure~\ref{fig:method}b & C++ & 1 core of an AMD EPYC 7713 \\
CPU-parallel & Fully parallel & Figure~\ref{fig:method}d & Python (PyTorch) & 24 cores of an AMD EPYC 7713 \\
GPU-ordered & Partially parallel & Figure~\ref{fig:method}c & Python (PyTorch) & 1 NVIDIA A100-SXM4 (40\,GB) \\
SURGE & Fully parallel & Figure~\ref{fig:method}d & Python (PyTorch) & 1 NVIDIA A100-SXM4 (40\,GB) \\
\bottomrule
\end{tabularx}
\end{table}

\clearpage
\begin{table}[p]
\centering\footnotesize
\caption{\textbf{Match of SURGE to the serial solution, each river network run with the number of iterations it needs.}}
\label{tab:accuracy}
\setlength{\aboverulesep}{0pt}\setlength{\belowrulesep}{0pt}\renewcommand{\arraystretch}{1.05}%
\setlength{\tabcolsep}{5pt}%
\rowcolors{2}{tabpale}{tabband}%
\begin{tabular}{lrcccccc}
\toprule
\rowcolor{tabhead}\hd{River network} & \hd{Cells compared} & \hd{Median $\Cr$\textsuperscript{\#}} & \hd{$\boldsymbol{k}$$^{*}$} & \hd{Median $\mathrm{NSE}$} & \hd{Median $\mathrm{KGE}$} & \hd{5th pct $\mathrm{KGE}$} & \hd{Max $|\mathrm{bias}|$ [\%]} \\
\midrule
30 arcmin & 18{,}329 & 0.15 & 2 & 0.99995 & 0.99963 & 0.9954 & 0.35 \\
15 arcmin & 34{,}707 & 0.29 & 3 & 0.99993 & 0.99953 & 0.9939 & 0.46 \\
5 arcmin & 106{,}661 & 0.86 & 7 & 0.99995 & 0.99954 & 0.9928 & 0.60 \\
3 arcmin & 197{,}446 & 1.54 & 11 & 0.99992 & 0.99948 & 0.9906 & 0.74 \\
1 arcmin & 650{,}742 & 4.53 & 30 & 0.99992 & 0.99948 & 0.9901 & 0.85 \\
\bottomrule
\end{tabular}
\par\vspace{3pt}
{\footnotesize\raggedright
\textit{Notes:} Every river network is driven by the 2010 daily runoff of Section~\ref{sec:data} and compared with the CPU-serial solution over its high-discharge cells ($\overline{Q}>100$~\ms). Both solutions start from the same field, spun up by a one-year integration with eight iterations, so the difference comes from stopping the iteration early. pct: percentile.\par
\textsuperscript{\#}\,The Courant number $c_k\,\Delta t/\Delta x$ of each cell, with the kinematic wave speed $c_k$ of Section~\ref{sec:courant} taken from the same year, reported as the median over the compared cells.\par
$^{*}$\,The smallest iteration count at which 95\% of the compared cells reach $\mathrm{KGE}\geq0.99$.\par}
\end{table}

\clearpage

\clearpage

\clearpage

\clearpage
\clearpage

\clearpage

\clearpage

\clearpage

\clearpage

\clearpage
\setcounter{figure}{0}\setcounter{table}{0}\setcounter{equation}{0}
\renewcommand{\thefigure}{S\arabic{figure}}
\renewcommand{\thetable}{S\arabic{table}}
\renewcommand{\theequation}{S\arabic{equation}}
\renewcommand{\theHequation}{S\arabic{equation}}\renewcommand{\theHtable}{S\arabic{table}}\renewcommand{\theHfigure}{S\arabic{figure}}%

{\centering\Large\bfseries Supplementary Materials for\\
``SURGE: GPU-parallel river routing with the implicit kinematic wave''\par}
\vspace{1.4em}

\section*{Contents}
\begingroup\hypersetup{linkcolor=black}\setlength{\parskip}{0pt}
\newcommand{\sitoc}[4]{\par\noindent\hangindent=\dimexpr#1+11.8em\relax\hangafter=1\hspace*{#1}\makebox[11.8em][l]{#2}#3\dotfill\pageref{#4}\par}%
\noindent
\sitoc{0pt}{Supplementary Note 1.}{From the integral water balance to the cell equation}{sn:1}
\sitoc{0pt}{Supplementary Note 2.}{Routing equations and solution methods of Table~\ref{tab:routingfamilies}}{sn:2}
\sitoc{1.6em}{Supplementary Note 2.1.}{Kinematic wave}{sn:2.1}
\sitoc{1.6em}{Supplementary Note 2.2.}{Local inertial}{sn:2.2}
\sitoc{1.6em}{Supplementary Note 2.3.}{Muskingum and Muskingum--Cunge}{sn:2.3}
\sitoc{1.6em}{Supplementary Note 2.4.}{Storage and travel time}{sn:2.4}
\sitoc{1.6em}{Supplementary Note 2.5.}{Unit hydrograph and linear time-invariant routing}{sn:2.5}
\sitoc{1.6em}{Supplementary Note 2.6.}{Nonlinear reservoir per link}{sn:2.6}
\sitoc{0pt}{Supplementary Note 3.}{The gain does not depend on Manning's formula}{sn:3}
\sitoc{0pt}{Table S1.}{Model source files read for Table~\ref{tab:routingfamilies}}{tab:sourcesread}
\sitoc{0pt}{Table S2.}{Match of SURGE to the serial solution for river networks across different spatial resolutions}{tab:thresholds}
\sitoc{0pt}{Table S3.}{Match of SURGE to the serial solution in daily discharge, annual peaks, and water volume}{tab:morescores}
\sitoc{0pt}{Table S4.}{Sources of the difference between SURGE and the serial solution}{tab:sources}
\sitoc{0pt}{Table S5.}{Wall-clock and speedup of the four configurations at five resolutions}{tab:scaling}
\sitoc{0pt}{Table S6.}{Iterations and wall-clock of SURGE at three routing time steps}{tab:timestep}
\sitoc{0pt}{Algorithm S1.}{One routing time step of SURGE}{sn:alg}
\endgroup

\clearpage

\section*{Supplementary Note 1.\hspace{1em}From the integral water balance to the cell equation}
\secanchor{1}{sn:1}

Section~\ref{sec:schemes} of the main text writes the water balance of a cell directly, as a statement about fluxes at the two ends of the cell. Here, we derive that statement from the integral balance and identify the step at which the implicit choice is made.

Over one cell, from $x$ to $x+\Delta x$, and one time step, from $t$ to $t+\Delta t$, the change in stored water is balanced by what enters minus what leaves, plus the lateral inflow,
\begin{equation}
\begin{split}
\int_{x}^{x+\Delta x}\!\! A(\xi,t+\Delta t)\,\mathrm{d}\xi-\int_{x}^{x+\Delta x}\!\! A(\xi,t)\,\mathrm{d}\xi
= {}& \int_{t}^{t+\Delta t}\!\! Q(x,\tau)\,\mathrm{d}\tau
- \int_{t}^{t+\Delta t}\!\! Q(x+\Delta x,\tau)\,\mathrm{d}\tau \\
& + \int_{t}^{t+\Delta t}\!\!\int_{x}^{x+\Delta x}\!\! q(\xi,\tau)\,\mathrm{d}\xi\,\mathrm{d}\tau ,
\end{split}
\label{eq:continuity}
\end{equation}
with $\xi$ [m] the position along the cell and $\tau$ [s] the time within the step. Based on the two assumptions stated in Section~\ref{sec:schemes}, the integrals over the cell can be turned into products with $\Delta x$ and the lateral term into $q\,\Delta x\,\Delta t$,
\begin{equation}
\left[A(t+\Delta t)-A(t)\right]\Delta x
= \int_{t}^{t+\Delta t}\!\! Q(x,\tau)\,\mathrm{d}\tau
- \int_{t}^{t+\Delta t}\!\! Q(x+\Delta x,\tau)\,\mathrm{d}\tau
+ q\,\Delta x\,\Delta t .
\label{eq:reachintegral}
\end{equation}
Each remaining integral is the volume that passes one end of the cell during the step, and nothing so far fixes when within the step that volume is evaluated. That is the choice described in Section~\ref{sec:schemes}. Replacing each integral by the discharge at the end of the step times $\Delta t$ is the implicit choice, and dividing by $\Delta t$ then gives Equation~\eqref{eq:reachbalance} of the main text. The explicit choice would use the discharges at the start of the step instead.

\clearpage
\section*{Supplementary Note 2.\hspace{1em}Routing equations and solution methods of Table~\ref{tab:routingfamilies}}
\secanchor{2}{sn:2}
\label{sec:appendixC}

Table~\ref{tab:routingfamilies} of the main text classifies current models by the equation they solve and by how they advance the river network, and Section~\ref{sec:schemes} gives the equations that SURGE itself solves. Here, we provide the evidence behind the classification, recording what each model solves in the channel and how it advances the river network, taken from the model descriptions and, where the source is public, from the code itself. Table~\ref{tab:sourcesread} lists the files read. Models are grouped by the equation they solve, since within a group the equation is common and only the solution method differs.

\subsection*{Supplementary Note 2.1.\hspace{1em}Kinematic wave}
\secanchor{2.1}{sn:2.1}

The models in this group solve continuity along a cell closed by the kinematic relation between area and discharge, Equations~\eqref{eq:kwpde} and \eqref{eq:kinematic} of the main text, which combine into
\begin{equation}
\frac{\partial A}{\partial t}+\frac{\partial Q}{\partial x}=q,
\qquad
A=\alpha Q^{\beta},
\qquad
\alpha=\left(\frac{nP^{2/3}}{\sqrt{S_0}}\right)^{3/5},
\quad \beta=\tfrac{3}{5},
\label{eq:appC-kw}
\end{equation}
with $n$ [s\,m$^{-1/3}$] the Manning coefficient, $P$ [m] the wetted perimeter, and $S_0$ [-] the bed slope. Because $\beta<1$, the kinematic celerity $c_k=(\alpha\beta Q^{\beta-1})^{-1}$ rises with discharge, so no model in this group can be written as a fixed linear operator on the river network.

CWatM discretizes Equation~\eqref{eq:appC-kw} with the four-point implicit scheme, which leaves one scalar nonlinear equation per cell. CWatM solves that equation by Newton's method, at most ten iterations to a tolerance of $10^{-4}$, and visits cells in a precomputed downstream order, taking the inflow from upstream cells already updated in the same step. That ordering is the recursion this study reformulates.

LISFLOOD solves the same discretization but groups pixels into ordered sets, after \citetsi{liu2014layered_si}. Pixels within a set are independent and are advanced together; sets are processed in series from the headwaters.

wflow solves Equation~\eqref{eq:appC-kw} by Newton's method and partitions the river network into subbasins by Strahler order, grouping the subbasins by their distance to the outlet. Subbasins within a group run on separate threads and the groups run in sequence.

MOSART advances Equation~\eqref{eq:appC-kw} explicitly. Each cell takes its upstream inflow from the previous time step, so cells carry no ordering, and stability is maintained by sub-cycling the channel routing on a local step $T_{\mathrm{local}}=T_{\mathrm{channel}}/D_{\mathrm{local}}$, with $D_{\mathrm{local}}$ set empirically from channel slope, width, length and upstream drainage area.

mizuRoute offers kinematic wave tracking, which propagates the analytical solution of Equation~\eqref{eq:appC-kw} along characteristics rather than on a fixed grid.

SURGE uses the same discretization as CWatM, cell for cell, and differs from it only in the order in which the cells are solved. It advances every cell simultaneously by the parallel fixed-point iteration of Section~\ref{sec:jacobi} for a fixed number of iterations. Because the two share a discretization, the CPU-serial reference of Section~\ref{sec:experiments} solves exactly the equations that SURGE solves, and the differences reported in Section~\ref{sec:globalrunoff} measure the iteration alone.

\subsection*{Supplementary Note 2.2.\hspace{1em}Local inertial}
\secanchor{2.2}{sn:2.2}

CaMa-Flood retains the pressure gradient and the local acceleration and drops only the convective term, giving an explicit update in which the friction term is treated semi-implicitly,
\begin{equation}
Q^{\,n+1}=W\,\frac{Q^{\,n}/W-g\,\Delta t\,h_{f}\,\dfrac{\partial (h+z)}{\partial x}}
{1+g\,\Delta t\,n^{2}\,\left|Q^{\,n}/W\right|\,h_{f}^{-7/3}},
\label{eq:appC-inertial}
\end{equation}
with $W$ [m] the channel width, $h_{f}$ [m] the flow depth between neighboring cells, $h$ [m] the water depth, $z$ [m] the bed elevation, $n$ [s\,m$^{-1/3}$] the Manning coefficient, and $g$ [m\,s$^{-2}$] the gravitational acceleration. Every cell is updated from the previous step, so the loop over cells carries no ordering and is threaded directly. The number of time steps within a model step follows a Courant condition on the code's own admissible step,
\begin{equation}
\Delta t_{\min}=\min_{i}\;\lambda\,\frac{\Delta x_{i}}{\sqrt{g\,h_{i}}},
\qquad
N_{t}=\left\lceil \Delta t_{\mathrm{model}}/\Delta t_{\min}\right\rceil ,
\label{eq:appC-cfl}
\end{equation}
with $\lambda$ [-] a safety factor below one, so refining the grid shortens $\Delta x_i$ and raises $N_t$.

HyMAP offers a kinematic, a diffusive and a local inertial option for the channel, each advanced explicitly, so every cell takes its upstream inflow from the previous step and the loop over cells carries no ordering.

\subsection*{Supplementary Note 2.3.\hspace{1em}Muskingum and Muskingum--Cunge}
\secanchor{2.3}{sn:2.3}

Storage routing through a cell gives the four-coefficient update
\begin{equation}
Q_{\mathrm{out}}^{\,t+1}=C_{1}I^{\,t+1}+C_{2}I^{\,t}+C_{3}Q_{\mathrm{out}}^{\,t}+C_{4}q_{\mathrm{lat}},
\qquad
C_{i}=C_{i}(K,X,\Delta t),
\label{eq:appC-musk}
\end{equation}
with $I$ [\ms] the inflow from upstream, $q_{\mathrm{lat}}$ [\ms] the lateral inflow to the cell, $K$ a travel time and $X$ a weighting between inflow and outflow. The presence of $I^{\,t+1}$, the upstream outflow at the new time, is what makes the cell depend on its upstream neighbor within the step.

RAPID holds $K$ and $X$ constant, which makes Equation~\eqref{eq:appC-musk} linear, and assembles it over the whole river network. The routing step is then one distributed linear solve, or an application of the precomputed Muskingum operator $\mathbf{M}=(\mathbf{I}-C_{1}\mathbf{N})^{-1}$ with $\mathbf{N}$ the river network connectivity and $\mathbf{I}$ the identity matrix, so all cells advance together.

$\delta$MC keeps the same form but recomputes $K=\Delta x/c_k$ each step from the current discharge, with $X$ constant. Because $I^{\,t+1}$ is required, the implementation advances the river network one topological group at a time.

The National Water Model uses Muskingum--Cunge with time-varying parameter estimates and routes flows from upstream to downstream in a cascade, neglecting backwater.

mRM uses Muskingum--Cunge with coefficients derived at the model's own resolution and advances the cells from upstream to downstream.

HRR routes the hillslope with a kinematic wave and the channel with Muskingum--Cunge, and advances the river network from upstream to downstream. Its released code runs blocks of the river network on separate MPI processes at the same time.

SWAT+ \citepsi{arnold1998swat_si, bieger2017swatplus_si} offers Muskingum and the variable storage coefficient method of \citetsi{williams1969flood_si}. In the latter, the travel time is taken from the water in the channel and the current discharge, which makes the coefficient move with the flow. Reaches are advanced through a downstream command sequence.

\subsection*{Supplementary Note 2.4.\hspace{1em}Storage and travel time}
\secanchor{2.4}{sn:2.4}

The remaining global models release water from a cell as a function of what the cell holds,
\begin{equation}
\frac{\mathrm{d}V}{\mathrm{d}t}=\sum Q_{\text{in}}-Q_{\mathrm{out}},
\qquad
Q_{\mathrm{out}}=\frac{v}{\ell}\,V,
\label{eq:appC-storage}
\end{equation}
where $V$ [m$^3$] is the water stored in the cell and $\ell$ [m] is the river length through it, and the models differ in how the velocity $v$ [m\,s$^{-1}$] is obtained.

WaterGAP2 takes $v$ from the Manning--Strickler equation with a hydraulic radius recomputed from the river depth each day, so the release tracks the flow. The water balances are integrated with an explicit Euler method, and because a cell's lakes, reservoirs and river are not independent of the cells above it, the computation starts at the most upstream cells and continues downstream.

TRIP, and H08 which adopts the same river module, fix $v$ at $0.5$~m\,s$^{-1}$. The release then depends on the cell's own storage and the inflow of the same step, so both codes update the cells level by level along a river sequence, upstream first. At that velocity, a parcel advances $0.5$~m\,s$^{-1}\times86{,}400$~s $\approx 43$~km in a day, short of a one-degree cell.

PCR-GLOBWB~2 routes globally with a travel-time characteristic solution whose velocity comes from the mean discharge of the preceding five years together with Manning's equation, so the velocity is climatological rather than flow dependent. The model also offers a kinematic wave, advanced with a time-explicit variable sub-time-stepping scheme set by the minimum Courant number; that option is not the configuration used for its global runs.

\subsection*{Supplementary Note 2.5.\hspace{1em}Unit hydrograph and linear time-invariant routing}
\secanchor{2.5}{sn:2.5}

If the travel time through a cell is fixed and contributions from upstream add, the routed discharge at a point is a convolution of upstream runoff with a stored impulse response,
\begin{equation}
Q_{o}(t)=\sum_{s}\;\sum_{\kappa=0}^{\kappa_{\max}} \varphi_{s\rightarrow o}(\kappa)\,q_{s}(t-\kappa\Delta t)\,\Delta x_{s},
\label{eq:appC-uh}
\end{equation}
which carries no ordering because every term is independent. Here $Q_o$ [m$^3$\,s$^{-1}$] is the discharge at a point $o$, the outer sum runs over the cells $s$ that drain to $o$, $q_s\,\Delta x_s$ [m$^3$\,s$^{-1}$] is the runoff that enters cell $s$, and $\varphi_{s\rightarrow o}(\kappa)$ [-] is the fraction of that runoff that reaches $o$ after $\kappa$ time steps, up to $\kappa_{\max}$.

Lohmann routing, in its RVIC implementation, builds the impulse responses $\varphi_{s\rightarrow o}$ in a preprocessing step and evaluates Equation~\eqref{eq:appC-uh} against stored convolution rings. mizuRoute offers the same as its impulse response option. \citetsi{hascoet2026diffrouting_si} formulate the whole linear time-invariant family, including linear Muskingum, as Equation~\eqref{eq:appC-uh} written as block-sparse convolution layers, which is what allows a GPU implementation and automatic differentiation.

\subsection*{Supplementary Note 2.6.\hspace{1em}Nonlinear reservoir per link}
\secanchor{2.6}{sn:2.6}

Two models in Table~\ref{tab:routingfamilies} pose a nonlinear ordinary differential equation for each link rather than a discretized partial differential equation along the channel, so neither fits the groups above.

Hillslope-link routing integrates the coupled system with dense-output Runge--Kutta methods that allow each link to advance on its own local step, exchanging data asynchronously across a partition of the river network.

Tiger-HLM solves the same class of link equations on CPU threads, advancing the links in batches rather than one at a time. Its GPU acceleration is in the hillslope model, not in the routing.

\clearpage
\section*{Supplementary Note 3.\hspace{1em}The gain does not depend on Manning's formula}
\secanchor{3}{sn:3}

Section~\ref{sec:courant} derives the gain $g_c$ from the cell equation with the Manning power law, Equation~\eqref{eq:kinematic}, and obtains $g_c=\Cr/(1+\Cr)$. The bound $g_c<1$, which is what the convergence argument needs, holds for a wider class of channel relations.

Write the storage term of Equation~\eqref{eq:cellscalar} as a general function $A(Q)$ of the outflow, $Q_{\mathrm{out}}=Q(x{+}\Delta x,$ $t{+}\Delta t)$, so the cell equation becomes
\begin{equation}
\frac{\Delta t}{\Delta x}\,Q_{\mathrm{out}} + A\!\left(Q_{\mathrm{out}}\right) = b ,
\label{eq:generalcell}
\end{equation}
with $A(Q)=\alpha Q^{\beta}$ the particular choice made in the main text. Differentiating Equation~\eqref{eq:generalcell} with respect to the inflow $Q_{\mathrm{in}}=Q(x,t{+}\Delta t)$, which enters only through $b$, gives
\begin{equation}
g_c = \frac{\partial Q_{\mathrm{out}}}{\partial Q_{\mathrm{in}}}
= \frac{\Delta t/\Delta x}{\Delta t/\Delta x + A'\!\left(Q_{\mathrm{out}}\right)} .
\label{eq:generalgain}
\end{equation}
Any relation in which the water stored in a cell increases with the discharge leaving it, $A'>0$, therefore gives $0<g_c<1$. The Manning power law is one such relation, with $A'(Q)=\alpha\beta Q^{\beta-1}>0$, and substituting it recovers Equation~\eqref{eq:gain}. The convergence of SURGE thus rests on storage increasing with discharge, a property every physically sensible channel relation has, and not on the exponent $\beta=3/5$ or on Manning's formula in particular. What does depend on the particular relation is the rate, since $A'$ sets the kinematic wave speed and so the Courant number.

\clearpage
\begin{table}[!htbp]
\centering\footnotesize
\caption{\textbf{Model source files read for Table~\ref{tab:routingfamilies} in the main text.}}
\label{tab:sourcesread}
\setlength{\aboverulesep}{0pt}\setlength{\belowrulesep}{0pt}\renewcommand{\arraystretch}{1.05}%
\setlength{\tabcolsep}{5pt}%
\rowcolors{2}{tabpale}{tabband}%
\begin{tabular}{>{\raggedright\arraybackslash}p{2.3cm}>{\raggedright\arraybackslash}p{4.2cm}>{\raggedright\arraybackslash}p{6.8cm}c}
\toprule
\rowcolor{tabhead}\hd{Model} & \hd{Repository} & \hd{File} & \hd{Last changed} \\
\midrule
CaMa-Flood & \texttt{global-hydrodynamics/\allowbreak CaMa-Flood\_v4} & \texttt{src/\allowbreak cmf\_calc\_outflw\_mod.F90, src/\allowbreak cmf\_ctrl\_physics\_mod.F90} & 2025 \\
CWatM & \texttt{iiasa/\allowbreak CWatM} & \texttt{cwatm/\allowbreak \allowbreak hydrological\_modules/\allowbreak \allowbreak routing\_reservoirs/\allowbreak t5.cpp} & 2023 \\
$\delta$MC & \texttt{mhpi/\allowbreak dMC-Juniata-hydroDL2} & \texttt{dMC/\allowbreak physics/\allowbreak explicit\_mc.py} & 2023 \\
H08 & \texttt{h08model/\allowbreak H08} & \texttt{riv/\allowbreak bin/\allowbreak calc\_outflw.f} & 2023 \\
\citetsi{hascoet2026diffrouting_si} & \texttt{TristHas/\allowbreak DiffRoute} & \texttt{diffroute/\allowbreak router.py, diffroute/\allowbreak conv} & 2026 \\
Hillslope-link & \texttt{Iowa-Flood-Center/\allowbreak asynch} & \texttt{src/\allowbreak advance.c, src/\allowbreak partition.c} & 2022 \\
HRR & \texttt{beighley/\allowbreak HRR} & \texttt{HRR\_Model/\allowbreak main15day.f90, riverrouting15.f90, qchannel\_mc15.f90} & 2017 \\
HyMAP & \texttt{NASA-LIS/\allowbreak LISF} & \texttt{lis/\allowbreak routing/\allowbreak HYMAP2\_router/\allowbreak \allowbreak HYMAP2\_model.F90,\allowbreak{} HYMAP2\_model\_core.F90} & 2026 \\
LISFLOOD & \texttt{ec-jrc/\allowbreak lisflood-code} & \texttt{src/\allowbreak lisflood/\allowbreak \allowbreak hydrological\_modules/\allowbreak \allowbreak kinematic\_wave\_parallel.py} & 2024 \\
Lohmann routing & \texttt{UW-Hydro/\allowbreak RVIC} & \texttt{rvic/\allowbreak convolution.py} & 2015 \\
mizuRoute & \texttt{ESCOMP/\allowbreak mizuRoute} & \texttt{route/\allowbreak build/\allowbreak src/\allowbreak main\_route.f90, kwt\_route.f90} & 2026 \\
MOSART & \texttt{E3SM-Project/\allowbreak E3SM} & \texttt{components/\allowbreak mosart/\allowbreak src/\allowbreak \allowbreak riverroute/\allowbreak MOSART\_physics\_mod.F90,\allowbreak{} RunoffMod.F90} & 2024 \\
mRM & \texttt{mhm-ufz/\allowbreak mHM} & \texttt{src/\allowbreak mRM/\allowbreak mo\_mrm\_routing.f90} & 2020 \\
National Water Model & \texttt{NCAR/\allowbreak wrf\_hydro\_nwm\_public} & \texttt{src/\allowbreak Routing/\allowbreak module\_channel\_routing.F90} & 2025 \\
PCR-GLOBWB 2 & \texttt{UU-Hydro/\allowbreak PCR-GLOBWB\_model} & \texttt{model/\allowbreak routing.py} & 2024 \\
RAPID & \texttt{c-h-david/\allowbreak rapid} & \texttt{src/\allowbreak rapid\_routing.F90, src/\allowbreak rapid\_mus\_mat.F90, src/\allowbreak rapid\_get\_Qdam.F90} & 2024 \\
SWAT+ & \texttt{swat-model/\allowbreak swatplus} & \texttt{src/\allowbreak ch\_rtday.f90, src/\allowbreak command.f90} & 2025 \\
Tiger-HLM & \texttt{PrincetonUniversity/\allowbreak Tiger\_HLM\_Routing} & \texttt{src/\allowbreak routing.cpp} & 2025 \\
TRIP & \texttt{ovmuller/\allowbreak TRIPpy} & \texttt{TRIPpy.v3.0.py} & 2025 \\
WaterGAP2 & \texttt{Zenodo \texttt{10.5281/\allowbreak zenodo.6902111}} & \texttt{source/\allowbreak routing.cpp, source/\allowbreak rout\_prepare.cpp} & 2022 \\
wflow & \texttt{Deltares/\allowbreak Wflow.jl} & \texttt{Wflow/\allowbreak src/\allowbreak routing/\allowbreak surface/\allowbreak \allowbreak surface\_kinwave.jl} & 2026 \\
\bottomrule
\end{tabular}
\end{table}

\clearpage
\begin{table}[!htbp]
\centering\footnotesize
\caption{\textbf{Match of SURGE to the serial solution for river networks across different spatial resolutions.} The runs, the reference, and the metrics are the same as in Table~\ref{tab:accuracy} in the main text, each river network run with its number of iterations $k$. The rows above 100\,\ms\ repeat Table~\ref{tab:accuracy}. pct: percentile.}
\label{tab:thresholds}
\setlength{\aboverulesep}{0pt}\setlength{\belowrulesep}{0pt}\renewcommand{\arraystretch}{1.05}%
\setlength{\tabcolsep}{5pt}%
\begin{tabular}{lrrrrr}
\toprule
\rowcolor{tabhead}\hd{Cells above} & \hd{Cells compared} & \hd{Median $\mathrm{KGE}$} & \hd{5th pct $\mathrm{KGE}$} & \hd{$\mathrm{KGE}\geq0.99$} & \hd{Max $|\mathrm{bias}|$ [\%]} \\
\midrule
\qband{30 arcmin, $k=2$}
$>$100\,\ms & 18{,}329 & 0.99963 & 0.9954 & 98.8\% & 0.35 \\
$>$10\,\ms & 47{,}122 & 0.99999 & 0.9973 & 99.5\% & 0.35 \\
$>$1\,\ms & 60{,}750 & $>$0.99999 & 0.9977 & 99.6\% & 0.39 \\
\qband{15 arcmin, $k=3$}
$>$100\,\ms & 34{,}707 & 0.99953 & 0.9939 & 97.5\% & 0.46 \\
$>$10\,\ms & 118{,}405 & 0.99996 & 0.9973 & 99.2\% & 0.48 \\
$>$1\,\ms & 218{,}674 & $>$0.99999 & 0.9983 & 99.6\% & 0.48 \\
\qband{5 arcmin, $k=7$}
$>$100\,\ms & 106{,}661 & 0.99954 & 0.9928 & 96.5\% & 0.60 \\
$>$10\,\ms & 356{,}414 & 0.99994 & 0.9971 & 98.9\% & 0.60 \\
$>$1\,\ms & 1{,}098{,}971 & $>$0.99999 & 0.9990 & 99.6\% & 0.60 \\
\qband{3 arcmin, $k=11$}
$>$100\,\ms & 197{,}446 & 0.99948 & 0.9906 & 95.3\% & 0.74 \\
$>$10\,\ms & 650{,}884 & 0.99992 & 0.9965 & 98.5\% & 0.74 \\
$>$1\,\ms & 1{,}969{,}185 & $>$0.99999 & 0.9989 & 99.5\% & 0.74 \\
\qband{1 arcmin, $k=30$}
$>$100\,\ms & 650{,}742 & 0.99948 & 0.9901 & 95.0\% & 0.85 \\
$>$10\,\ms & 2{,}140{,}502 & 0.99993 & 0.9964 & 98.4\% & 0.89 \\
$>$1\,\ms & 6{,}386{,}655 & $>$0.99999 & 0.9990 & 99.5\% & 0.89 \\
\bottomrule
\end{tabular}
\end{table}

\clearpage
\begin{table}[!htbp]
\centering\footnotesize
\caption{\textbf{Match of SURGE to the serial solution in daily discharge, annual peaks, and water volume} for the five global river networks, each run with the number of iterations $k$ of Table~\ref{tab:accuracy} in the main text. The 2010 runs and the CPU-serial reference are those of Table~\ref{tab:accuracy}, compared day by day at every cell. The metrics are those of Section~\ref{sec:metrics}, with $\rho$ the correlation in Equation~\eqref{eq:kge}, $\mathrm{rRMSE}$ from Equation~\eqref{eq:rrmse}, $\Delta Q_{\mathrm{peak}}^{\mathrm{r}}$ from Equation~\eqref{eq:peakerror}, $\Delta t_{\mathrm{peak}}$ from Equation~\eqref{eq:peaktiming}, and the global volume bias from Equation~\eqref{eq:volbias}. The $|\Delta t_{\mathrm{peak}}|\leq1$ day column gives the percentage of cells whose annual peak falls on the same day or one day apart. All but the global volume bias are taken over the high-discharge cells of Table~\ref{tab:accuracy}. pct: percentile.}
\label{tab:morescores}
\setlength{\aboverulesep}{0pt}\setlength{\belowrulesep}{0pt}\renewcommand{\arraystretch}{1.05}%
\setlength{\tabcolsep}{6pt}%
\rowcolors{2}{tabpale}{tabband}%
\begin{tabular}{lcrrrrr}
\toprule
\rowcolor{tabhead}\hd{River network} & \hd{$\boldsymbol{k}$} & \hd{5th pct $\boldsymbol{\rho}$} & \hd{95th pct rRMSE} & \hd{95th pct $|\Delta Q_{\mathrm{peak}}^{\mathrm{r}}|$} & \hd{$|\Delta t_{\mathrm{peak}}|\leq1$ day} & \hd{Global volume bias} \\
\midrule
30 arcmin & 2 & 0.998 & 0.14 & 2.0\% & 99.2\% & $+$0.024\% \\
15 arcmin & 3 & 0.997 & 0.18 & 2.6\% & 99.1\% & $+$0.030\% \\
5 arcmin & 7 & 0.996 & 0.22 & 3.0\% & 98.8\% & $+$0.034\% \\
3 arcmin & 11 & 0.994 & 0.26 & 3.6\% & 98.4\% & $+$0.037\% \\
1 arcmin & 30 & 0.994 & 0.25 & 3.7\% & 98.2\% & $+$0.040\% \\
\bottomrule
\end{tabular}
\end{table}

\clearpage
\begin{table}[!htbp]
\centering\footnotesize
\caption{\textbf{Sources of the difference between SURGE and the serial solution} on the 5 arc-minute river network. Each row compares two one-year runs driven by the 2010 daily runoff from the same start, over the high-discharge cells of Table~\ref{tab:accuracy} of the main text, with the metrics of Section~\ref{sec:metrics}. SURGE in the paper runs in single precision with $k=7$ and four Newton steps per iteration; CPU-serial runs in double precision and stops its Newton solve on a tolerance. GPU-ordered solves the cells level by level and so equals SURGE with $k=L$. The rRMSE of Equation~\eqref{eq:rrmse} is a fraction of the annual-mean discharge, so the last row is 22\% of the annual mean at the 95th percentile, at least $10^{5}$ times the two rows above it. pct: percentile.}
\label{tab:sources}
\setlength{\aboverulesep}{0pt}\setlength{\belowrulesep}{0pt}\renewcommand{\arraystretch}{1.05}%
\setlength{\tabcolsep}{5pt}%
\rowcolors{2}{tabpale}{tabband}%
\begin{tabular}{lp{0.40\linewidth}rr}
\toprule
\rowcolor{tabhead}\hd{Source} & \hd{Runs compared} & \hd{95th pct rRMSE} & \hd{Max $|\mathrm{bias}|$ [\%]} \\
\midrule
Single precision & SURGE, $k=7$, single against double precision & $1.7\times10^{-6}$ & 0.0002 \\
Four Newton steps & GPU-ordered in double precision against CPU-serial & $7.5\times10^{-8}$ & 0.0002 \\
Stopping at $k=7$ & SURGE in double precision, $k=7$, against GPU-ordered in double precision & 0.22 & 0.60 \\
\bottomrule
\end{tabular}
\end{table}

\clearpage
\begin{table}[!htbp]
\centering\footnotesize
\caption{\textbf{Wall-clock and speedup of the four compute configurations at five resolutions.} These are the values plotted in Figure~\ref{fig:throughput} of the main text. Cells counts the river cells of each global river network, Levels its topological levels (i.e., GPU-ordered steps through one at a time), and $k$ the iterations that SURGE and CPU-parallel take, both with four Newton steps per iteration. The four timing columns are the configurations of Table \ref{tab:schemes} in the main text. CPU-serial and CPU-parallel run on an AMD EPYC 7713, on one core and on 24 cores, and GPU-ordered and SURGE on one NVIDIA A100 (40 GB). GPU times are the median of three timed runs and CPU times come from a single run. Each is the wall-clock per simulated day, which is 20 routing time steps of 4,320 s (Table \ref{tab:app_parameters}), taken as the mean over 600 time steps after 10 warm-up steps on a compute node used by no other job, with the GPU synchronized before and after the timed loop and no data transfer or disk output inside it (Section \ref{sec:experiments}). The speedup column is SURGE over CPU-serial.}
\label{tab:scaling}
\setlength{\aboverulesep}{0pt}\setlength{\belowrulesep}{0pt}\renewcommand{\arraystretch}{1.05}%
\setlength{\tabcolsep}{5pt}%
\rowcolors{2}{tabpale}{tabband}%
\begin{tabular}{lrrcrrrrr}
\toprule
\rowcolor{tabhead}\hd{Resolution} & \hd{Cells} & \hd{Levels} & \hd{$\boldsymbol{k}$} & \hd{CPU-serial} & \hd{CPU-parallel} & \hd{GPU-ordered} & \hd{SURGE} & \hd{Speedup} \\
\midrule
30 arcmin & 70{,}648 & 116 & 2 & 327\,ms & 104\,ms & 1.35\,s & 1.96\,ms & 167$\times$ \\
15 arcmin & 267{,}950 & 251 & 3 & 1.26\,s & 229\,ms & 2.93\,s & 2.49\,ms & \textbf{505}$\times$ \\
5 arcmin & 2{,}307{,}532 & 782 & 7 & 12.7\,s & 2.02\,s & 9.10\,s & 25.3\,ms & 501$\times$ \\
3 arcmin & 6{,}222{,}566 & 1{,}436 & 11 & 36.2\,s & 10.3\,s & 16.6\,s & 105\,ms & 346$\times$ \\
1 arcmin & 55{,}812{,}946 & 4{,}696 & 30 & 338\,s & 351\,s & 55.7\,s & 2.47\,s & 137$\times$ \\
\bottomrule
\end{tabular}
\end{table}

\clearpage
\begin{table}[!htbp]
\centering\footnotesize
\caption{\textbf{Iterations and wall-clock of SURGE at three routing time steps.} For each time step, $k$ is the smallest number of iterations at which 95\% of the high-discharge cells reach $\mathrm{KGE} \geq 0.99$, the criterion of Table~\ref{tab:accuracy} in the main text, over one year of 2010 daily runoff from the same start. The reference is CPU-serial on the 5 arc-minute river network and GPU-ordered in double precision on the 1 arc-minute one, which matches CPU-serial closely (Table~\ref{tab:sources}). Updates a day is $k$ passes of the iteration over every cell in each time step of a day. The last two columns are the wall-clock of SURGE per routing time step and per simulated day, taken on one NVIDIA A100 (40 GB) with the protocol of Table~\ref{tab:scaling}, as the median of three repeats at 8,640 and 21,600 s.}

\label{tab:timestep}
\setlength{\aboverulesep}{0pt}\setlength{\belowrulesep}{0pt}\renewcommand{\arraystretch}{1.05}%
\setlength{\tabcolsep}{4pt}%
\rowcolors{2}{tabpale}{tabband}%
\begin{tabular}{lrrrrrrrr}
\toprule
\rowcolor{tabhead}\hd{River network} & \hd{$\boldsymbol{\Delta t}$ [s]} & \hd{Steps a day} & \hd{$\boldsymbol{k}$} & \hd{Updates a day} & \hd{$\mathrm{KGE}\geq0.99$} & \hd{Max $|\mathrm{bias}|$ [\%]} & \hd{Per step} & \hd{Per day} \\
\midrule
5 arcmin & 4{,}320 & 20 & 7 & 140 & 96.5\% & 0.60 & 1.27\,ms & 0.025\,s \\
5 arcmin & 8{,}640 & 10 & 12 & 120 & 95.6\% & 0.79 & 2.17\,ms & 0.022\,s \\
5 arcmin & 21{,}600 & 4 & 28 & 112 & 95.6\% & 0.91 & 5.07\,ms & 0.020\,s \\
1 arcmin & 4{,}320 & 20 & 30 & 600 & 95.0\% & 0.85 & 124\,ms & 2.47\,s \\
1 arcmin & 8{,}640 & 10 & 58 & 580 & 95.1\% & 0.97 & 239\,ms & 2.39\,s \\
1 arcmin & 21{,}600 & 4 & 140 & 560 & 95.0\% & 1.13 & 578\,ms & 2.31\,s \\
\bottomrule
\end{tabular}
\end{table}

\clearpage
\secanchor{S1}{sn:alg}
\begin{algorithm}[H]
\renewcommand{\thealgorithm}{S\arabic{algorithm}}\setcounter{algorithm}{0}
\caption{One routing time step of SURGE, $k$ iterations over the whole river network}
\label{alg:jacobi}
\small
\begin{tabbing}
xxx\=xxx\=xxx\=\kill
\textbf{Input:} $Q(x{+}\Delta x,t)$ for every cell, the lateral inflow $q$, \\
\> the number of iterations $k$, the number of Newton steps $m$, the floor $Q_{\min}=10^{-6}$\,\ms \\
\textbf{Output:} $Q(x{+}\Delta x,t{+}\Delta t)$ for every cell \\[3pt]
every cell sets $Q^{(0)}(x{+}\Delta x,t{+}\Delta t) \gets Q(x{+}\Delta x,t)$ \` (Equation~\eqref{eq:jacobiinit}) \\
\textbf{for} $j = 1$ \textbf{to} $k$, \textbf{all cells at once} \textbf{do} \\
\> gather $Q^{(j-1)}(x,t{+}\Delta t)$ by summing $Q^{(j-1)}(x{+}\Delta x,t{+}\Delta t)$ over the upstream cells \\
\> form $b^{(j)}$ \` (Equation~\eqref{eq:bjacobi}) \\
\> $\tilde{Q} \gets \max\!\left\{\tfrac{1}{2}\left[Q(x{+}\Delta x,t) + Q^{(j-1)}(x,t{+}\Delta t)\right],\, Q_{\min}\right\}$ \` (point for the warm start) \\
\> $Q_{\ast} \gets \max\!\left\{\dfrac{\tfrac{\Delta t}{\Delta x}Q^{(j-1)}(x,t{+}\Delta t) + \alpha\beta \tilde{Q}^{\beta-1} Q(x{+}\Delta x,t) + \Delta t\,q}{\tfrac{\Delta t}{\Delta x} + \alpha\beta \tilde{Q}^{\beta-1}},\, Q_{\min}\right\}$ \\
\> \textbf{for} $i = 1$ \textbf{to} $m$ \textbf{do} \` (Newton's method on Equation~\eqref{eq:cellscalar}) \\
\> \> $f \gets \tfrac{\Delta t}{\Delta x}Q_{\ast} + \alpha Q_{\ast}^{\beta} - b^{(j)}$ \` (how far Equation~\eqref{eq:cellscalar} is from balancing) \\
\> \> $f' \gets \tfrac{\Delta t}{\Delta x} + \alpha\beta Q_{\ast}^{\beta-1}$ \` (how fast its left side grows with $Q_{\ast}$) \\
\> \> $Q_{\ast} \gets \max\!\left\{Q_{\ast} - f/f',\, Q_{\min}\right\}$ \` (the estimate that would balance a straight line of that slope) \\
\> \textbf{end for} \\
\> $Q^{(j)}(x{+}\Delta x,t{+}\Delta t) \gets Q_{\ast}$, or $0$ if the cell has no inflow, \\
\> \> no discharge at the start of the time step and no lateral inflow \` (Equation~\eqref{eq:jacobiround}) \\
\textbf{end for} \\
\textbf{return} $Q^{(k)}(x{+}\Delta x,t{+}\Delta t)$
\end{tabbing}
\end{algorithm}

\noindent Note: Three details of Algorithm~\ref{alg:jacobi} go beyond the description in Section~\ref{sec:jacobi}.

The first is the starting point of the Newton solve. Rather than begin from the previous outflow, the algorithm linearizes the storage term of Equation~\eqref{eq:cellscalar} about $\tilde{Q}$, the mean of the discharge the cell carried at the start of the step and the inflow it has just gathered, and solves the resulting linear equation for $Q_{\ast}$. This costs one pass of arithmetic and no extra solve, and it places $Q_{\ast}$ close enough to the root that $m=4$ Newton steps bring the residual below the single-precision floor, as Table~\ref{tab:sources} shows.

The second is the floor $Q_{\min}=10^{-6}$\,\ms, which keeps the discharge positive so that $Q_{\ast}^{\beta-1}$ stays finite with $\beta<1$. The floor is eight orders of magnitude below the 100\,\ms\ threshold that defines the high-discharge cells of Section~\ref{sec:metrics}, so it is active only on cells that are effectively dry and never on a cell that enters the evaluation. The gain argument of Section~\ref{sec:courant} applies where the floor is inactive, which is everywhere the comparison is made.

The third is the dry-cell shortcut in the line that sets $Q^{(j)}$. A cell with no inflow, no discharge at the start of the step and no lateral inflow has $b^{(j)}=0$, and the exact solution of Equation~\eqref{eq:cellscalar} is then zero. Setting it directly avoids returning $Q_{\min}$ for cells that carry no water, which would otherwise accumulate a small spurious volume over a long run.

\clearpage
\bibliographystylesi{abbrvnat}
\bibliographysi{refs}

\end{document}